\documentclass[11pt,a4paper]{article}

\newif\ifpublic\publictrue

\ifpublic\else\usepackage{showkeys}\fi
\usepackage[bookmarks=true,hyperfigures=true,hidelinks,bookmarksnumbered,unicode]{hyperref}
\usepackage[nosort]{cite}
\usepackage[parsep]{collref}
\usepackage[english]{babel}
\usepackage[T1]{fontenc}
\usepackage[utf8]{inputenc}
\usepackage{lmodern}
\usepackage{amsfonts,amsbsy,dsfont,euscript,mathrsfs,fixmath}
\usepackage{amsmath,amssymb}
\usepackage{scalerel}
\usepackage{enumerate}
\usepackage{graphicx}
\usepackage{xcolor}

\DeclareFontEncoding{LS1}{}{}
\DeclareFontSubstitution{LS1}{stix}{m}{n}
\DeclareSymbolFont{stixsymbols}{LS1}{stixscr}{m}{n}
\SetSymbolFont{stixsymbols}{bold}{LS1}{stixscr}{b}{n}
\DeclareMathSymbol{\ell}{\mathalpha}{stixsymbols}{"6C}
\DeclareMathSymbol{\may}{\mathalpha}{stixsymbols}{"6D}
\DeclareMathSymbol{\kay}{\mathalpha}{stixsymbols}{"6B}
\makeatletter
\newcommand*{\textoverline}[1]{$\overline{\hbox{#1}}$}
\makeatother

\usepackage[a4paper,text={160mm,247mm},centering]{geometry}
\allowdisplaybreaks[3]
\numberwithin{equation}{section}

\title{The first-order \texorpdfstring{$\mathcal{E}$}{E}-model for auxiliary field sigma models}
\author{Nicola Baglioni, Ben Hoare and Parita Shah}

\begin{document}

\pdfbookmark[1]{Title Page}{title}
\thispagestyle{empty}

\vspace*{2cm}
\begin{center}
\begingroup\Large\bfseries The first-order \texorpdfstring{$\mathcal{E}$}{E}-model for auxiliary field sigma models \par\endgroup
\vspace{1cm}

\begingroup Nicola Baglioni,${}^{a}$ Ben Hoare,${}^{b}$ Parita Shah${}^{b}$ \par\endgroup
\vspace{1cm}

\textit{${}^a$School of Mathematics and Physics, University of Queensland,
\\
St Lucia, Brisbane, Queensland 4072, Australia\\~~\\
${}^b$Department of Mathematical Sciences,
\\Durham University, Durham DH1 3LE, UK}
\vspace{5mm}

\begingroup\ttfamily\small
n.baglioni@uq.edu.au, ben.hoare@durham.ac.uk, parita.r.shah@durham.ac.uk\par
\endgroup
\vspace{5mm}

\vfill

\textbf{Abstract}\vspace{5mm}

\begin{minipage}{12.5cm}\small
We construct the first-order auxiliary field $\mathcal{E}$-model as a unifying framework for a large class of auxiliary field sigma models.
The auxiliary field sigma models generalise the T\textoverline{T} deformation by coupling to an auxiliary Lie-algebra valued vector field $v_\pm$ and introducing a function $E(v_\pm)$ encoding the deformation.
As for its standard counterpart, the auxiliary field $\mathcal{E}$-model is defined on a Drinfel'd double target space, with the vector $v_\pm$ now encoded in a scalar field $V$ valued in the double.
To recover the auxiliary field sigma models, we integrate out the degrees of freedom associated to a Lagrangian subalgebra, finding agreement with known models from the literature.
Assuming the integrability of the corresponding standard $\mathcal{E}$-model, we formulate a condition for the classical integrability of the auxiliary field $\mathcal{E}$-model for different classes of function $E(V)$ and analyse solutions.
\end{minipage}

\vspace*{4cm}

\end{center}

\newpage

\section{Introduction}\label{sec:intro}

The auxiliary field sigma models, first introduced in~\cite{Ferko:2024ali}, capture a large class of deformations of 2d sigma models generalising the T\textoverline{T} deformation and its cousins.
By introducing an auxiliary Lie-algebra valued vector field $v_\pm$ these deformations can be written in terms of two functionals.
The first depends on the fields of the undeformed model and is quadratic in $v_\pm$, while the second depends on an a priori unspecified function of $v_\pm$, denoted $E(v_\pm)$.
Different choices of the function $E(v_\pm)$ give the T\textoverline{T} deformation~\cite{Zamolodchikov:2004ce,Smirnov:2016lqw,Cavaglia:2016oda} (see, e.g. \cite{Jiang:2019epa,Ferko:2021loo,He:2025ppz} for review), the root-T\textoverline{T} deformation~\cite{Rodriguez:2021tcz,Ferko:2022cix,Babaei-Aghbolagh:2022leo,Borsato:2022tmu}, as well as higher spin generalisations~\cite{Smirnov:2016lqw, Conti:2019dxg,Hernandez-Chifflet:2019sua}. The construction of auxiliary field sigma models was inspired by the Ivanov--Zupnik formalism for duality-invariant nonlinear electrodynamics in 4d~\cite{Ivanov:2003uj,Ivanov:2002ab}.
See, e.g., \cite{Babaei-Aghbolagh:2022uij,Conti:2022egv,Ferko:2023wyi,Ferko:2024zth,Ferko:2024yua} for further related work in higher dimensions.

When considering the auxiliary field deformation of an integrable sigma model, an important question is when does the deformation preserve integrability?
This question has been investigated on a case-by-case basis in the literature, for example, the PCM~\cite{Ferko:2024ali}, its non-abelian T-dual~\cite{Bielli:2024khq}, the Yang-Baxter deformation~\cite{Bielli:2024fnp} and, most recently, the current-current deformation of the WZW model~\cite{Ferko:2026eci}. Auxiliary field sigma models have also been studied in other contexts, including integrable sectors of gravity~\cite{Cesaro:2025msv, Bielli:2026vit} and their solitonic solutions~\cite{Ferko:2025bhv}. The question of integrability can be broken down into two parts.
First, how do we couple the auxiliary field to the fields of the undeformed theory, and second, what functions $E(v_\pm)$ preserve integrability?
Our goal in this paper is to provide an answer to these questions for the large class of integrable sigma models that can be written as an $\mathcal{E}$-model.

\medskip

The $\mathcal{E}$-model is a first-order (Hamiltonian) formulation of a large class of sigma models defined on a Drinfel'd double $D$~\cite{Klimcik:1995dy,Klimcik:1996nq,Klimcik:2015gba}.
The symplectic structure is determined by a current algebra Poisson bracket, while the Hamiltonian is defined in terms of a linear operator $\mathcal{E}$ acting on $\mathfrak{d} = \operatorname{Lie}(D)$, which squares to the identity.
Starting from the first-order action, different second-order sigma models, which are Poisson-Lie T-dual~\cite{Klimcik:1995ux,Klimcik:1995jn}, can be recovered by integrating out degrees of freedom associated with different Lagrangian subalgebras of $\mathfrak{d}$.
It is worth noting that the term $\mathcal{E}$-model is also sometimes used to refer to the second-order action found after integrating out these degrees of freedom.

The formalism of integrable $\mathcal{E}$-models is closely related to affine Gaudin models~\cite{Vicedo:2017cge,Vicedo:2019dej,Lacroix:2020flf} and 4d Chern-Simons~\cite{Costello:2013zra,Costello:2019tri,Lacroix:2020flf}, both of which are frameworks for constructing 2d integrable sigma models.
Since it is not directly relevant to this work, we will not describe these frameworks in detail.
The relevant point is that relativistic 2d integrable sigma models arising from 4d Chern-Simons with disorder defects can be recast as integrable $\mathcal{E}$-models~\cite{Lacroix:2020flf}.
From the 4d Chern-Simons setup, and boundary and regularity conditions on the gauge field, one can identify the Drinfel'd double $\mathfrak{d}$ and the involutive operator $\mathcal{E}$.
Integrability is then ensured by the existence of a map $\mathbf{p}_z: \mathfrak{d} \to \mathfrak{g}^{\mathbb{C}}$ that depends meromorphically on a complex parameter $z$ and satisfies
\begin{equation}\label{pzproperty}
[\mathbf{p}_z (\mathcal{E}_+U),\mathbf{p}_z (\mathcal{E}_-U)]
= \mathbf{p}_z[\mathcal{E}_+U,\mathcal{E}_-U] ~, \qquad U \in \mathfrak{d} ~,
\end{equation}
where $\mathcal{E}_\pm = \mathcal{E} \pm 1$.

Assuming that we have an $\mathcal{E}$-model and the associated map $\mathbf{p}_z$ satisfying~\eqref{pzproperty}, we demonstrate how to construct the auxiliary field $\mathcal{E}$-model, with the auxiliary field now a scalar field $V$ valued in the Drinfel'd double $\mathfrak{d}$.
We derive a condition on the function $E(V)$ for the auxiliary field $\mathcal{E}$-model to be integrable.
This condition is automatically satisfied for
\begin{equation}\label{eq:cond1}
\mathcal{E}_\pm\,\frac{\partial E}{\partial V} \propto \mathcal{E}_\pm V.
\end{equation}
The functions $E(V)$ satisfying~\eqref{eq:cond1} belong to a large class and include those that give rise to the T\textoverline{T} deformation and its higher spin generalisations ~\cite{Smirnov:2016lqw, Conti:2019dxg,Hernandez-Chifflet:2019sua}. We also present a more general analysis of the integrability condition that goes beyond the class of functions $E(V)$ satisfying \eqref{eq:cond1} and requires modifying the map $\mathbf{p}_z$.

\bigskip

We start in section \ref{sec:auxEmodel} by deriving the auxiliary field $\mathcal{E}$-model for the principal chiral model and its non-abelian T-dual, following a standard Buscher type procedure (see, e.g.,~\cite{Buscher:1987sk,Buscher:1987qj,Rocek:1991ps,delaOssa:1992vci} and references therein) and choosing a special gauge, generalising the duality-symmetric actions of~\cite{Tseytlin:1990nb,Tseytlin:1990va}.
Guided by the form of this action, we present the general auxiliary field $\mathcal{E}$-model in section \ref{sec:genafemodel} for an arbitrary Drinfel'd double. In section 3, we investigate the classical integrability of this deformed model.
After reviewing the Lax connection for the standard $\mathcal E$-model, we extend the construction to the auxiliary field case and derive a condition on the interaction function $E(V)$ ensuring the existence of a flat Lax connection. In section~\ref{sec:intchoice}, we then identify classes of functions satisfying this condition, including those corresponding to the T\textoverline{T} deformation and its higher-spin generalisations, and explore more general solutions. Finally, in section~\ref{examples} we apply the general construction of the auxiliary field $\mathcal E$-model to the complex and real doubles, $\mathfrak{d}=\mathfrak{g}^{\mathbb{C}}$ and $\mathfrak{d}=\mathfrak{g}\oplus\mathfrak{g}$. This gives the auxiliary field deformations of the Yang-Baxter deformation and current-current deformation of the WZW model, providing explicit examples of the universal framework. We conclude in section 5 with a discussion of our results and potential directions for future work.

\section{The auxiliary field \texorpdfstring{$\mathcal{E}$}{E}-model}\label{sec:auxEmodel}

In this section, we construct a first-order $\mathcal{E}$-model formulation for auxiliary field sigma models. We begin with the principal chiral model and its non-abelian T-dual, using a Buscher type gauging procedure to motivate the introduction of an auxiliary field valued in the Drinfel'd double. Following this, we formulate the auxiliary field $\mathcal{E}$-model for a general Drinfel'd double and obtain the corresponding second-order action by integrating out the degrees of freedom associated with a Lagrangian subalgebra, providing a universal framework for describing auxiliary field deformations of integrable sigma models.

\subsection{The auxiliary field \texorpdfstring{$\mathcal{E}$}{E}-model: principal chiral model}\label{sec:pcmafemodel}

To motivate the construction of the auxiliary field $\mathcal{E}$-model on the Drinfel'd double, we begin by reviewing how the principal chiral model (PCM) can be uplifted to an $\mathcal{E}$-model~\cite{Klimcik:1995dy,Klimcik:1996nq,Klimcik:2015gba}.
The PCM is a 2d integrable sigma model whose target space is the Lie group $G$ equipped with a bi-invariant metric.
Its action can be written in terms of the pullback of the right-invariant Maurer-Cartan form $j_\alpha = \partial_\alpha g g^{-1}$ valued in the Lie algebra $\mathfrak{g} = \operatorname{Lie}(G)$, where $g\in G$ and $\tau, \sigma$ are time and space coordinates on the 2d spacetime.
We will mostly use light-cone coordinates, $\sigma^\pm = \frac{1}{2} (\tau \pm \sigma)$, and take the 2d spacetime to be flat Minkowski space with the metric components $\eta_{+-} = \eta_{-+} = -2 $ and $\eta^{+-} = \eta^{-+} = -\tfrac{1}{2} $.
The action of the PCM is given by
\unskip\footnote{We take $G$ to be a simple or semi-simple Lie group and the bilinear form $\operatorname{tr}(\cdot)$ over the Lie algebra generators is negative definite for the compact real form so that the kinetic terms above have the correct sign.\vspace{3pt}}
\begin{equation}\label{PCMaction}
\begin{aligned}
\mathcal{S}_{\mathrm{PCM}}&= -\frac{1}{2}\int d^2\sigma \operatorname{tr}(j_+ j_-) ~.
\end{aligned}
\end{equation}

Let us now gauge the right-acting global symmetry, $j_\pm \rightarrow j_\pm -gA_\pm g^{-1}$, while introducing a Lagrange multiplier field $\phi \in \mathfrak{g}$ that enforces the vanishing of the field strength for the gauge field
\begin{equation}\label{PCM-gaugedaction}
\begin{aligned}
S &=- \int d^2\sigma \, \operatorname{tr}\Big(\frac{1}{2}(j_+-gA_+g^{-1}) (j_- - gA_-g^{-1})-\frac12\phi F_{+-}\Big) ~,
\end{aligned}
\end{equation}
where the field strength is $F_{+-}=\partial_+A_--\partial_-A_++[A_+,A_-]$. This action has a gauge symmetry given by $g\to gh^{}$, $A\to h^{-1} A h^{} + h^{-1} dh$ and $\phi \to h^{-1} \phi h^{}$ where $h\in G$.
Integrating out $\phi$, we can solve $F_{+-} = 0$ by setting $A_\pm$ to be pure gauge, i.e., $A_\pm = h^{-1}\partial_\pm h $. We can then recover the action of the PCM~\eqref{PCMaction} by redefining $g\to gh$.

Alternatively, we may gauge fix $A_\sigma=0$ and integrate out $A_\tau$. This yields an action that depends not only on $g$ but also on the Lagrange multiplier $\phi$
\begin{equation}\label{PCMgaugedtoE}
\begin{aligned}
S&=\int d^2\sigma \, \operatorname{tr}\Big(\frac{1}{2}j_\sigma^2+\frac12(\partial_\sigma\phi)^2+\partial_\sigma\phi\, g^{-1} j_\tau g\Big) ~.
\end{aligned}
\end{equation}
If we further integrate out $\phi$, then we recover the action of the PCM given in \eqref{PCMaction}. Since $\phi$ appears in \eqref{PCMgaugedtoE} only through $\partial_\sigma\phi$, we treat $p\equiv\partial_\sigma\phi$ as an independent field and eliminate it via its algebraic equation of motion.
\unskip\footnote{The Jacobian associated with this redefinition is purely a one-loop effect and does not affect the classical analysis considered here. See~\cite{Schwarz:1992te} for a more detailed discussion.\vspace{3pt}}

With this in mind, we now turn to the $\mathcal{E}$-model action for the PCM (see, e.g.,~\cite{Klimcik:2015gba})
\begin{equation}\label{E-action}
\begin{aligned}
S_\mathcal{E}
&= \frac{1}{2} \int d^2\sigma \,
\big\langle \partial_\tau l l^{-1} , \partial_\sigma l l^{-1} \big\rangle - \frac{1}{12}
\int d^3 \sigma \,
\varepsilon^{ijk}
\big\langle
\partial_i l l^{-1},\,
[\partial_j l l^{-1},\, \partial_k l l^{-1}]
\big\rangle
\\ & \quad - \frac{1}{2} \int d^2\sigma \,
\big\langle \partial_\sigma l l^{-1} , \mathcal{E} \partial_\sigma l l^{-1} \big\rangle ~.
\end{aligned}
\end{equation}
Here $l$ is a field valued in the Drinfel'd double $D$ whose Lie algebra is $\mathfrak{d}=\mathfrak{g}\dot{+}\mathfrak{g}^{\mathrm{ab}}$, where $\mathfrak{g}^{\mathrm{ab}}$ is the abelianisation of $\mathfrak{g}$ and we denote the direct sum of vector spaces by $\dot{+}$.
The Lie bracket on $\mathfrak{d}$ is given by $[X_1,X_2] = [x_1+ y_1^{\mathrm{ab}},x_2+ y_2^{\mathrm{ab}}] = [x_1,x_2] + ([x_1,y_2]^{\mathrm{ab}} + [y_1,x_2]^{\mathrm{ab}})$, while the non-degenerate invariant bilinear form is $\big\langle X_1,X_2\big\rangle=\big\langle (x_1+ y_1^{\mathrm{ab}}),(x_2+ y_2^{\mathrm{ab}})\big\rangle=\operatorname{tr}(x_1y_2)+\operatorname{tr}(y_1x_2)$ where $x_{1,2}, y_{1,2} \in \mathfrak{g}$.
The operator $\mathcal{E}: \mathfrak{d}\rightarrow\mathfrak{d}$ is a constant linear map that is self-adjoint and involutive, i.e $\mathcal{E}^t = \mathcal{E}$ and $\mathcal{E}^2 = 1$.
Explicitly, its action is given by
$\mathcal{E}(x+y^{\mathrm{ab}})=-y- x^{\mathrm{ab}}$ where $x,y \in \mathfrak{g}$.
\unskip\footnote{Note that it is equivalent to take $\big\langle X_1,X_2\big\rangle=\big\langle (x_1+ y_1^{\mathrm{ab}}),(x_2+ y_2^{\mathrm{ab}})\big\rangle=-\operatorname{tr}(x_1y_2)-\operatorname{tr}(y_1x_2)$ and $\mathcal{E}(x+y^{\mathrm{ab}})=y+x^{\mathrm{ab}}$ together with a parity transformation $\sigma \to - \sigma$.\vspace{3pt}}

Now decomposing $l=gh$, with $g\in G$ and $h \in G^{\mathrm{ab}}$ allows us to rewrite the action~\eqref{E-action} as
\begin{equation}\label{decomposed021action}
\begin{aligned}
S_\mathcal{E}
&= \int d^2\sigma \,
\big\langle \partial_\sigma h h^{-1} ,
g^{-1} \partial_\tau g \big\rangle - \frac{1}{2} \int d^2\sigma \,
\big\langle \partial_\sigma g g^{-1}
+ g\partial_\sigma h h^{-1} g^{-1} , \mathcal{E} \big( \partial_\sigma g g^{-1}
+ g\partial_\sigma h h^{-1}g^{-1} \big) \big\rangle ~.
\end{aligned}
\end{equation}
Setting $h = \exp(\phi^{\mathrm{ab}})$ and recalling that $G^{\mathrm{ab}}$ is abelian, i.e. $\partial_\sigma h h^{-1} = \partial_\sigma \phi^{\mathrm{ab}}$, we find that the gauge-fixed action \eqref{PCMgaugedtoE} precisely agrees with the $\mathcal{E}$-model action \eqref{decomposed021action}.

\medskip

We can perform the same procedure starting from the auxiliary field PCM~\cite{Ferko:2024ali} to obtain the corresponding auxiliary field $\mathcal{E}$-model action.
The auxiliary field PCM action, as given in~\cite{Ferko:2024ali}, is defined in terms of the field $g \in G$, an auxiliary vector field $v_\pm$ valued in the Lie algebra $\mathfrak{g}$ whose equations of motion are algebraic, and an arbitrary scalar function $E(v_\pm)$
\unskip\footnote{{Since here $j_\pm = \partial_\pm g g^{-1}$, to compare to the results of~\cite{Ferko:2024ali} we redefine $g\to g^{-1}$.}\vspace{3pt}}
\begin{equation}\label{PCM-AFaction}
S_{\mathrm{AF-PCM}}
=\int d^2 \sigma \, \mathrm{tr} \Big(\frac{1}{2}(j_{+}-2v_+)(j_{-}-2v_-) - v_{+} v_{-}\Big)
+ \int d^2\sigma \, E(v_\pm) ~.
\end{equation}
Often $E(v_\pm)$ is taken to be a function of $\nu = \mathrm{tr}(v_{+} v_{+}) \, \mathrm{tr}(v_{-} v_{-})$, which yields the T\textoverline{T} deformation and its generalisations.
Here we leave it as an arbitrary function of $v_\pm$ with the goal of determining conditions on the form of $E(v_\pm)$ sufficient to preserve integrability.
However, it will be useful to keep the particular case when $E(v_\pm)$ is a function of $\nu$ in mind since this is known to preserve integrability~\cite{Ferko:2024ali}.

Following a similar gauging procedure as above, we obtain an action that depends not only on $g$ and $v_\pm=v_\tau\pm v_\sigma$, but also on the Lagrange multiplier $\phi \in \mathfrak{g}$
\begin{equation}\label{phijvaction}
\begin{aligned}
S& = \int d^2\sigma \,
\operatorname{tr}\Big(\frac{1}{2}(j_\sigma)^2 + \frac{1}{2}(\partial_\sigma\phi)^2 +\partial_\sigma \phi \, g^{-1} j_\tau g \Big)
\\ & \quad - \int d^2\sigma \, \operatorname{tr}\Big((j_\sigma-v_\sigma)^2 +(\partial_\sigma\phi + g^{-1}v_\tau g)^2 \Big) + \int d^2\sigma \, E(v_\pm) ~. \end{aligned}
\end{equation}
As expected, when the Lagrange multiplier $\phi$ is integrated out, we recover the auxiliary field PCM action \eqref{PCM-AFaction}.

Motivated by the form of the action~\eqref{phijvaction}, we package the components of the vector field $v_\pm=v_\tau\pm v_\sigma$ in a scalar field valued in the Drinfel'd double $\mathfrak{d}$
\begin{equation}
V = v_\sigma - v_\tau^{\mathrm{ab}} ~.
\end{equation}
The action~\eqref{phijvaction} can then be rewritten as an action on the Drinfel'd double, with $V$ playing the role of the auxiliary field
\begin{equation}\label{E-AFaction}
\begin{aligned}
S_{\mathrm{AF}\text{-}\mathcal{E}
}
&=
\frac{1}{2}\int d^2 \sigma \,
\big\langle \partial_\tau l l^{-1},\,\partial_\sigma l l^{-1} \big\rangle - \frac{1}{12}
\int d^3 \sigma \,
\varepsilon^{ijk}
\big\langle
\partial_i l l^{-1},\,
[\partial_j l l^{-1},\, \partial_k l l^{-1}]
\big\rangle
\\
&\quad
- \frac{1}{2}\int d^2 \sigma \,
\big\langle
\partial_\sigma l l^{-1},\,
\mathcal{E}\, \partial_\sigma l l^{-1}
\big\rangle + \int d^2 \sigma \,
\big\langle
(\partial_\sigma l l^{-1}-V),\,
\mathcal{E}\,( \partial_\sigma l l^{-1}-V)
\big\rangle
+\int d^2\sigma \, E(V) ~.
\end{aligned}
\end{equation}
As before, to recover the action \eqref{phijvaction}, we decompose $l=gh$ with $g\in G$ and $h=\exp(\phi^{\mathrm{ab}})\in G^{\mathrm{ab}}$, and set $V=v_\sigma - v_\tau^{\mathrm{ab}}$ with $v_{\tau,\sigma}\in\mathfrak{g}$.
Therefore, the auxiliary field $\mathcal{E}$-model~\eqref{E-AFaction} indeed reproduces the auxiliary field PCM~\eqref{PCM-AFaction} if we subsequently integrate out $\phi$.

The non-abelian T-dual of the PCM can be found from the $\mathcal{E}$-model by switching the decomposition to $l=hg$ with $h = \exp(\phi^{\mathrm{ab}})\in G^{\mathrm{ab}}$ and $g \in G$.
To obtain the auxiliary field non-abelian T-dual of the PCM, we therefore consider the auxiliary field $\mathcal{E}$-model action \eqref{E-AFaction} with the decomposition $l=h g$ and set $V=v_\sigma-v_\tau^{\mathrm{ab}}$.
Integrating out $p = \partial_\sigma g g^{-1}$ we indeed find the non-abelian T-dual of the auxiliary field PCM
\begin{equation}
S_{\mathrm{AF\text{-}dual}}
= \int d^2\sigma \,
\,
\operatorname{tr}\Big(\frac{1}{2}
\left(\partial_{+} \phi + 2 v_{+}\right)
\frac{1}{1 + \mathrm{ad}_{\phi}}
\left(\partial_{-} \phi - 2 v_{-}\right)
+ v_{+} v_{-}
\Big)
+ \int d^2\sigma \, E(v_\pm) ~,
\end{equation}
as constructed in~\cite{Bielli:2024khq} up to a parity transformation.

\subsection{The auxiliary field \texorpdfstring{$\mathcal{E}$}{E}-model: general definition}\label{sec:genafemodel}

Thus far we have constructed a first-order action for the auxiliary field $\mathcal{E}$-model from which we recover both the PCM and its non-abelian T-dual.
Our proposal is that the action~\eqref{E-AFaction} as written can be taken to be the auxiliary field $\mathcal{E}$-model for a general Drinfel'd double $\mathfrak{d}$ with Lie bracket $[,]$ and bilinear form $\big\langle,\big\rangle$, and involutive, self-adjoint operator $\mathcal{E}$.
Therefore, we take the general definition of the first-order auxiliary field $\mathcal{E}$-model to be
\begin{equation}\label{eq:actemodelgen}
\begin{aligned}
S_{\mathrm{AF}-\mathcal{E}}
=
& \frac12\int d^2 \sigma \,
\big\langle \partial_\tau l l^{-1},\partial_\sigma l l^{-1} \big\rangle- \frac{1}{12}
\int d^3 \sigma \,
\varepsilon^{ijk}
\big\langle
\partial_i l l^{-1},
[\partial_j l l^{-1}, \partial_k l l^{-1}]
\big\rangle
\\
&-\frac12\int d^2 \sigma \,
\big\langle
\partial_\sigma l l^{-1},
\mathcal{E} \partial_\sigma l l^{-1}
\big\rangle + \int d^2 \sigma \,
\big\langle
(\partial_\sigma l l^{-1}-V),
\mathcal{E}( \partial_\sigma l l^{-1}-V)
\big\rangle + \int d^2\sigma \, E(V) ~.
\end{aligned}
\end{equation}
In section \ref{examples} we will introduce an overall normalisation constant $N$, which will be fixed depending on the choice of $\mathfrak{d}$, but for now we set $N=1$.
Since $\mathcal{E}$ is involutive, $\mathcal{E}^2 = 1$, we can introduce $\mathcal{V}_\pm$ as the eigenspaces of $\mathcal{E}$ with eigenvalues $\pm 1$, which we additionally require to satisfy $\dim \mathcal{V}_\pm = \frac12 \dim \mathfrak{d}$.
We also have that $\big\langle \mathcal{V}_+,\mathcal{V}_-\big\rangle = 0$ since $\mathcal{E}$ is self-adjoint, $\mathcal{E}^t = \mathcal{E}$.

Let us compute the equations of motion of the auxiliary field $\mathcal{E}$-model \eqref{eq:actemodelgen}.
Defining
\begin{equation}
{\mathsf{A}}_\sigma=-\partial_\sigma ll^{-1} ~,
\end{equation}
varying the auxiliary field gives
\begin{equation}\label{eomforVAF-E}
\begin{aligned}
&2\mathcal{E} (V+\mathsf{A}_\sigma)+E_V=0 ~,
\end{aligned}
\end{equation}
where $E_V = \frac{dE}{dV}$ denotes the derivative of $E(V)$ with respect to $V$.
On the other hand, varying the group-valued field $l$ yields the equation of motion
\begin{equation}\label{E-AFeomj}
\partial_\tau {\mathsf{A}}_\sigma + \partial_\sigma \big(\mathcal{E}(2V+{\mathsf{A}}_\sigma)\big) - [\mathcal{E} (2V+{\mathsf{A}}_\sigma), {\mathsf{A}}_\sigma] = 0 ~,
\end{equation}
which can be solved by setting
\begin{equation}\label{E-AFsolj}
{\mathsf{A}}_\tau = -\partial_\tau ll^{-1} = - \mathcal{E}(2V+\mathsf{A}_\sigma) ~.
\end{equation}
For $E(V)=0$, the auxiliary field equation of motion simplifies to $V=-{\mathsf{A}}_\sigma$, and integrating it out recovers the standard $\mathcal{E}$-model action \eqref{E-action}.

In order to compare with the literature and consider different choices of Drinfel'd double, e.g. those that result in integrable deformations such as the Yang-Baxter deformation~\cite{Klimcik:2002zj,Klimcik:2008eq} or the current-current deformation of the WZW model~\cite{Sfetsos:2013wia}, it will be beneficial to construct the general second-order action found by integrating out the degrees of freedom associated with a Lagrangian subalgebra of $\mathfrak{d}$~\cite{Klimcik:1995dy,Klimcik:1996nq,Klimcik:2015gba,Polyakov:1983tt}.

Let us fix a Lagrangian subalgebra $\mathfrak{b} \subset \mathfrak{d}$ satisfying $\dim \mathfrak{b} = \tfrac{1}{2} \dim \mathfrak{d}$, and $
\big\langle \mathfrak{b}, \mathfrak{b} \big\rangle = 0$.
We decompose the field $l$ as $l=\hat{l}b $, for $\hat{l}\in D$ and $b\in B$, where $B$ is the Lie group associated with the Lie algebra $\mathfrak{b}$.
Implementing this redefinition, the action~\eqref{eq:actemodelgen} is now given by
\begin{equation}
\begin{aligned}
S_{\mathrm{AF}-\mathcal{E}}&=
\frac12
\int d^2\sigma \, \Big(\big\langle \mathcal{A},\mathcal{E} \mathcal{A}\big\rangle - \big\langle(\partial_\tau \hat{l}\hat{l}^{-1} - 2\mathcal{E}V),\mathcal{E}(\partial_\tau \hat{l}\hat{l}^{-1} - 2\mathcal{E} V) \big\rangle + 2\big\langle V, \mathcal{E}V \big\rangle\Big)
\\ & \quad -\frac12 \int d^2\sigma\,\big\langle \partial_\tau \hat{l}\hat{l}^{-1},\partial_\sigma \hat{l}\hat{l}^{-1} \big\rangle -\frac{1}{12}\int d^3 \sigma \,
\varepsilon^{ijk}\big\langle
\partial_i \hat{l}\hat{l}^{-1},
[\partial_j \hat{l}\hat{l}^{-1}, \partial_k \hat{l}\hat{l}^{-1}]
\big\rangle+\int d^2 \sigma \, E(V) ~,
\end{aligned}
\end{equation}
where $\mathcal{A} = (\partial_\sigma \hat{l} \hat{l}^{-1} + \mathrm{Ad}_{\hat{l}}(\partial_\sigma b b^{-1}) - 2V +\mathcal{E}\partial_\tau \hat{l}\hat{l}^{-1})$ and we have used the properties $\big\langle\mathfrak{b},\mathfrak{b}\big\rangle=0$, and $\partial_\alpha b b^{-1}\in \mathfrak{b}$ to simplify the expression.
We further define
\begin{equation}
\mathcal{B}= (1 - \mathcal{P}) \mathcal{A} = \mathrm{Ad}_{\hat{l}} \big( \partial_\sigma b b^{-1}\big)
+ \big( 1 - \mathcal{P} \big) \big( \partial_\sigma \hat{l}\hat{l}^{-1}-2V + \mathcal{E}\partial_\tau \hat{l}\hat{l}^{-1} \big)
\in \mathrm{Ad}_{\hat{l}}\mathfrak{b} ~,
\end{equation}
by introducing a projection operator $\mathcal{P}$ such that $\operatorname{im} \mathcal{P} =\ker (1-\mathcal{P})= \mathcal{E} \operatorname{Ad}_{\hat{l}} \mathfrak{b}$, and $
\ker \mathcal{P} =\operatorname{im} (1-\mathcal{P})= \operatorname{Ad}_{\hat{l}} \mathfrak{b}$.
\unskip\footnote{Note that, for $X_1,X_2\in \mathfrak{d}$, this implies
$
\big\langle \mathcal{P} X_1 , \mathcal{P} X_2 \big\rangle = \big\langle (1-\mathcal{P}) X_1, (1-\mathcal{P})X_2\big\rangle = \big\langle \mathcal{P} X_1 , \mathcal{E}(1-\mathcal{P}) X_2\big\rangle = \big\langle (1-\mathcal{P}) X_1 , \mathcal{E}\mathcal{P} X_2 \big\rangle =0$.\vspace{3pt}}
The action can then be rewritten as
\begin{equation}\label{eq:tempact}
\begin{aligned}
S_{\mathrm{AF}-\mathcal{E}}&=
\frac12
\int d^2\sigma \, \Big(\big\langle \mathcal{B},\mathcal{E} \mathcal{B}\big\rangle + \big\langle\mathcal{P}(\partial_\sigma \hat{l}\hat{l}^{-1}-2V + \mathcal{E} \partial_\tau \hat{l}\hat{l}^{-1} ),\mathcal{E}\mathcal{P}(\partial_\sigma \hat{l}\hat{l}^{-1}-2V + \mathcal{E} \partial_\tau \hat{l}\hat{l}^{-1} ) \Big)
\\ & \quad -\frac12 \int d^2\sigma\,\Big(\big\langle(\partial_\tau \hat{l}\hat{l}^{-1} - 2\mathcal{E}V),\mathcal{E}(\partial_\tau \hat{l}\hat{l}^{-1} - 2\mathcal{E} V) \big\rangle - 2\big\langle V, \mathcal{E}V \big\rangle \Big) \\
& \quad -\frac12 \int d^2\sigma\,\big\langle \partial_\tau \hat{l}\hat{l}^{-1},\partial_\sigma \hat{l}\hat{l}^{-1} \big\rangle-\frac{1}{12}\int d^3 \sigma \,
\varepsilon^{ijk}\big\langle
\partial_i \hat{l}\hat{l}^{-1},
[\partial_j \hat{l}\hat{l}^{-1}, \partial_k \hat{l}\hat{l}^{-1}]
\big\rangle+\int d^2 \sigma \, E(V) ~.
\end{aligned}
\end{equation}

We now make the additional assumption~\cite{Lacroix:2020flf} that
\begin{equation}\label{eq:assumption}
\operatorname{Ad}_{\hat{l}} \mathfrak{b} \cap \mathcal{E} \operatorname{Ad}_{\hat{l}} \mathfrak{b} = 0 ~.
\end{equation}
This implies that the equation of motion for $\mathcal{B}$ is simply $\mathcal{B} = 0$, which also follows from acting with $(1-\mathcal{P})\mathcal{E}$ on the solution to the equation of motion for $l$ given in eq.~\eqref{E-AFsolj}
\begin{equation}\label{eomforB}
\operatorname{Ad}_{\hat{l}}(\partial_\sigma bb^{-1})=(1-\mathcal{P})(2V-\mathcal{E}\partial_\tau \hat{l}\hat{l}^{-1}-\partial_\sigma \hat{l}\hat{l}^{-1}) ~.
\end{equation}
Setting $\mathcal{B} = 0$ in the action~\eqref{eq:tempact} we obtain the second-order form of the auxiliary field $\mathcal{E}$-model
\unskip\footnote{To reach this form we have used the properties $\mathcal{P}^t = 1-\mathcal{P} = \mathcal{E}\mathcal{P}\mathcal{E}$, see, e.g.,~\cite{Lacroix:2020flf}.\vspace{3pt}}
\begin{equation}\label{AF-EactionwithP}
\begin{aligned}
S_{\mathrm{AF}-\mathcal{E}}&=\int d^2\sigma\,\Big(\frac{1}{4}\big\langle \partial_+\hat{l}\hat{l}^{-1},\mathcal{E}\mathcal{P}(\mathcal{E}+1)\partial_-\hat{l}\hat{l}^{-1}\big\rangle-\frac14\big\langle \partial_-\hat{l}\hat{l}^{-1},\mathcal{E}\mathcal{P}(\mathcal{E}-1)\partial_+\hat{l}\hat{l}^{-1}\big\rangle
\\& \qquad\qquad\quad -\big\langle (\partial_+\hat{l}\hat{l}^{-1} - (\mathcal{E}+1) V) ,\mathcal{E}\mathcal{P} (\partial_-\hat{l}\hat{l}^{-1} - (\mathcal{E}-1) V)\big\rangle \\
& \qquad -\frac{1}{12}\int d^3 \sigma \,
\varepsilon^{ijk}\big\langle
\partial_i \hat{l}\hat{l}^{-1},
[\partial_j \hat{l}\hat{l}^{-1}, \partial_k \hat{l}\hat{l}^{-1}]
\big\rangle+\int d^2 \sigma \, E(V) ~.
\end{aligned}
\end{equation}
The operators $\mathcal{E}\mathcal{P}(\mathcal{E}\pm1)$ are projectors with $\operatorname{im}\mathcal{E}\mathcal{P}(\mathcal{E}\pm1)=\operatorname{Ad}_{\hat{l}} \mathfrak{b}$ and $\operatorname{ker}\mathcal{E}\mathcal{P}(\mathcal{E}\pm1)=\mathcal{V}_\mp$.
The action \eqref{AF-EactionwithP} now has an additional right-acting $B$ gauge symmetry, due to the reparametrisation $l= \hat{l}b$, hence describes a relativistic auxiliary field sigma model on $D/B$.
The Lorentz symmetry of~\eqref{AF-EactionwithP} follows if we parametrise $V$ in terms of $v_\pm$ such that $(\mathcal{E}+1)V$ only depends on $v_+$ and $(\mathcal{E}-1)V$ only on $v_-$, and the function $E(V)$ is also Lorentz invariant.
To integrate out the auxiliary field $V$ we solve its equation of motion, which can be written as
\begin{equation}\label{eqforv}
V = \frac12 (\mathcal{E}+1) \mathcal{P} \partial_+ \hat{l}\hat{l}^{-1} +
\frac12 (\mathcal{E}-1) \mathcal{P} \partial_- \hat{l}\hat{l}^{-1}
+ \frac12 (\mathcal{E}\mathcal{P}- \mathcal{P}\mathcal{E} ) E_V ~.
\end{equation}
As a consistency check, if we set $E(V)=0$ and integrate out the auxiliary field $V$, we recover the standard second-order action for the $\mathcal{E}$-model on $D/B$~\cite{Klimcik:2015gba}.
\begin{equation}\label{EP-action}
\begin{aligned}
S_{{\mathcal{E}}}
&=
\int d^{2}\sigma\,\Big(
\frac14\big\langle
\partial_{+}\hat{l}\hat{l}^{-1},
\mathcal{E} \mathcal{P} (\mathcal{E}+1)
\partial_{-}\hat{l}\hat{l}^{-1}
\big\rangle
- \frac14
\big\langle
\partial_{-}\hat{l}\hat{l}^{-1},
\mathcal{E} \mathcal{P} (\mathcal{E}-1)\partial_{+}\hat{l}\hat{l}^{-1}
\big\rangle\Big)\\
&\qquad\qquad -
\frac{1}{12}
\int d^{3}\sigma\,
\epsilon^{ijk}
\big\langle
\partial_{i}\hat{l}\hat{l}^{-1},
[\partial_{j}\hat{l}\hat{l}^{-1},
\partial_{k}\hat{l}\hat{l}^{-1}]
\big\rangle ~.
\end{aligned}
\end{equation}

By choosing different Drinfel'd doubles, operators $\mathcal{E}$ and Lagrangian subalgebras $\mathfrak{b}$, the action \eqref{AF-EactionwithP} yields different auxiliary field sigma models.
In the following section, section \ref{sec:laxconnection}, we show that subject to suitably choosing the function $E(V)$, the auxiliary field deformation does not alter the integrability of the sigma model, i.e., if the sigma model is integrable before including the auxiliary field, then it is also integrable when we include it.
Finally, in section \ref{examples} we give the explicit examples of the auxiliary field $\eta$- and $\lambda$-deformations.

\section{Lax connection for the auxiliary field \texorpdfstring{$\mathcal{E}$}{E}-model}\label{sec:laxconnection}

In this section we investigate the integrability of the auxiliary field $\mathcal{E}$-model constructed above by building a Lax connection for the action \eqref{eq:actemodelgen} for suitable functions $E(V)$.
This construction assumes the existence of a Lax connection for the standard $\mathcal{E}$-model~\eqref{E-action} of the form considered in~\cite{Severa:2017kcs,Lacroix:2020flf}.
Therefore, we demonstrate that for these standard integrable $\mathcal{E}$-models, integrability is preserved by the auxiliary field subject to suitably choosing the function $E(V)$.

\subsection{Lax connection for the \texorpdfstring{$\mathcal{E}$}{E}-model}\label{sec:laxemodel}

We start by briefly reviewing the integrability of the standard $\mathcal{E}$-model \eqref{E-action} and the construction of a Lax connection following the approach of~\cite{Severa:2017kcs}, see also~\cite{Lacroix:2020flf}.
Besides setting our notation and conventions for the Lax connection, this review serves to highlight the structural ingredients needed for the integrability of the model.
It will also show how the same construction can be systematically extended to the auxiliary field $\mathcal{E}$-model \eqref{eq:actemodelgen}.

Sigma models constructed from the standard $\mathcal{E}$-model~\eqref{EP-action} have target space $D/B$, where the Lie group $B$ is associated to a Lagrangian subalgebra $\mathfrak{b} \subset \mathfrak{d}$.
They depend on the involutive operator $\mathcal{E}$ whose eigenspaces $\mathcal{V}_\pm$ with eigenvalue $\pm 1$ satisfy $\dim \mathcal{V}_\pm = \tfrac12 \dim \mathfrak{d}$.
The $\mathcal{E}$-model equation of motion~\cite{Klimcik:1995ux,Klimcik:1995jn,Severa:2017kcs} can be encoded in a $\mathfrak{d}$-valued 1-form $\mathsf{A} \in \Omega^{(1)}(\Sigma, \mathfrak{d})$, where $\Sigma$ denotes 2d spacetime, such that
$\mathsf{A}$ is flat on-shell
\begin{equation}\label{eq:aflat}
d\mathsf{A} + \frac 12 [\mathsf{A},\mathsf{A}] = 0 ~,
\end{equation}
and decomposes as
\begin{equation}\label{conditiononA}
\mathsf{A}=\mathsf{A}_++\mathsf{A}_- ~, \qquad \mathsf{A}_+\in \Omega^{(1,0)}(\Sigma,\mathcal{V}_+)~, \quad \mathsf{A}_-\in \Omega^{(0,1)}(\Sigma,\mathcal{V}_-) ~.
\end{equation}
Here $\Omega^{(1,0)}(\Sigma,\mathcal{V}_+)$ is the space of chiral 1-forms valued in $\mathcal{V}_+$, i.e., with only a $d\sigma^+$ leg in light-cone coordinates, while $\Omega^{(0,1)}(\Sigma,\mathcal{V}_+)$ is the space of antichiral 1-forms valued in $\mathcal{V}_-$, i.e., with only a $d\sigma^-$ leg in light-cone coordinates.
The decomposition~\eqref{conditiononA} follows from the observation that for $E = 0$, i.e. $V=-\mathsf{A}_\sigma$, if we set
\begin{equation}
\mathsf{A}_\sigma = - \partial_\sigma l l^{-1} ~, \qquad
\mathsf{A}_\tau = \mathcal{E}\mathsf{A}_\sigma~,
\end{equation}
then
\begin{equation}\label{apmstandard}
\mathsf{A}_\pm = \mathcal{E}_\pm\mathsf{A}_\sigma d\sigma^\pm ~,
\end{equation}
and the equation of motion~\eqref{E-AFeomj} implies that $\mathsf{A}$ is flat on-shell.
Here we have defined the maps $\mathcal{E}_\pm = \mathcal{E}\pm 1$ satisfying $\operatorname{im}(\mathcal{E}_\pm) = \mathcal{V}_\pm$.

The construction of a Lax connection then involves finding a constant linear map $\mathbf{p}_z: \mathfrak{d}\to \mathfrak{g}^{\mathbb{C}}$ that depends meromorphically on a free complex parameter $z$ and satisfies
\begin{equation}\label{pcondition}
[\mathbf{p}_z (\mathcal{E}_+U),\mathbf{p}_z (\mathcal{E}_-U)]
= \mathbf{p}_z[\mathcal{E}_+U,\mathcal{E}_-U] ~, \qquad U \in \mathfrak{d} ~.
\end{equation}
Note that this condition depends only on $\mathcal{E}$, not on the choice of Lagrangian subalgebra $\mathfrak{b}$.
Once we have found (or been given) such a map, it is possible to show that the flatness of $\mathsf{A}\in \Omega^1(\Sigma,\mathfrak{d})$ implies the flatness of $\mathbf{p}_z(\mathsf{A})\in \Omega^1(\Sigma,\mathfrak{g}^{\mathbb{C}})$, which then defines a Lax connection
\begin{equation}
\mathcal{L}(z) = \mathbf{p}_z(\mathsf{A}) = \mathbf{p}_z(\mathcal{E}_+ \mathsf{A}_\sigma) d\sigma^+ + \mathbf{p}_z(\mathcal{E}_- \mathsf{A}_\sigma) d\sigma^- ~,
\end{equation}
for the various Poisson-Lie T-dual sigma models associated with different choices of Lagrangian subalgebra $\mathfrak{b}$.

To find the Lax connection for a specific choice of $\mathfrak{b}$, we decompose $l= \hat{l}b$ for $\hat{l}\in D$ and $b \in B$ such that
\begin{equation}
\mathsf{A}_\sigma = -\partial_\sigma \hat{l}\hat{l}^{-1} - \operatorname{Ad}_{\hat{l}}\partial_\sigma b b^{-1} ~,
\end{equation}
and substitute in for $b$ using its equation of motion~\eqref{eomforB}, which for $E = 0$, i.e. $V = -\mathsf{A}_\sigma$, simplifies to
\begin{equation}
\operatorname{Ad}_{\hat{l}}(\partial_\sigma b b^{-1}) = (1-\mathcal{P})( \mathcal{E} \partial_\tau \hat{l}\hat{l}^{-1} - \partial_\sigma \hat{l}\hat{l}^{-1}) ~.
\end{equation}
Substituting into~\eqref{apmstandard} we find
\begin{equation}
\mathsf{A}_\pm = \mp \mathcal{E}_\pm\mathcal{P} \partial_\pm \hat{l}\hat{l}^{-1} d\sigma^\pm ~,
\end{equation}
hence the Lax connection can be written as
\begin{equation}\label{eq:standardlax}
\mathcal{L}(z) = -\mathbf{p}_z(\mathcal{E}_+ \mathcal{P} \partial_+ \hat{l}\hat{l}^{-1} ) d\sigma^+ + \mathbf{p}_z(\mathcal{E}_- \mathcal{P} \partial_- \hat{l}\hat{l}^{-1} ) d\sigma^- ~.
\end{equation}

The current algebra of the standard $\mathcal{E}$-model is~\cite{Klimcik:2015gba,Severa:2017kcs}
\unskip\footnote{This equation is valued in $\mathfrak{d}\otimes\mathfrak{d}$ with $\ell_{\mathbf{\underline{1}}} = \ell \otimes 1$ and $\ell_{\mathbf{\underline{2}}} = 1 \otimes \ell$.
$C_{\mathbf{\underline{12}}}$ is the split quadratic Casimir for $\mathfrak{d}$.
If we take $t^a$ to be a basis of $\mathfrak{d}$ and define $\kappa^{ab} = \langle t^a, t^b\rangle$, then $C_{\mathbf{\underline{12}}} = \kappa_{ab} t^a \otimes t^b$ where $\kappa_{ab}$ is the inverse of $\kappa^{ab}$.\vspace{3pt}}
\begin{equation}\label{Poissonbracket}
\{ \mathsf{A}_{\sigma\mathbf{\underline{1}}}(\sigma), \mathsf{A}_{\sigma\mathbf{\underline{2}}}(\sigma') \}
= [C_{\mathbf{\underline{12}}}, \mathsf{A}_{\sigma\mathbf{\underline{1}}}(\sigma) ] \delta(\sigma-\sigma')
+ C_{\mathbf{\underline{12}}}\, \delta'(\sigma-\sigma') ~.
\end{equation}
For standard integrable $\mathcal{E}$-models, acting with $\mathbf{p}_z \otimes \mathbf{p}_w$ on the current algebra will give the Poisson bracket of the Lax matrix, i.e. the spatial component of the Lax connection.
As observed in~\cite{Severa:2017kcs} this implies that the Lax matrix satisfies a Maillet bracket~\cite{Maillet:1985ek,Maillet:1985ec} and can, in principle, be used to construct an infinite tower of commuting conserved charges~\cite{Lacroix:2017isl}.

\medskip

In~\cite{Severa:2017kcs} it is shown how to construct such a map $\mathbf{p}_z$ when the Drinfel'd double $\mathfrak{d}$ takes the form $\mathfrak{g}\otimes W$.
Here $\mathfrak{g}$ is a simple or semi-simple Lie algebra with Lie bracket $[,]_\mathfrak{g}$ and non-degenerate invariant bilinear form $\operatorname{tr}(\cdot)$. $W$ is a 2d commutative associative algebra with a non-degenerate bilinear form $\theta: W\rightarrow \mathbb{R}$.
The Lie bracket and bilinear form on $\mathfrak{d}$ are then given by
\begin{equation}\begin{aligned}\label{eq:combilinear}
& [x_1\otimes w_1,x_2\otimes w_2]=[x_1,x_2]_\mathfrak{g}\otimes w_1w_2 ~, \qquad && x_1,x_2 \in \mathfrak{g}~,
\\ & \big\langle x_1\otimes w_1,x_2\otimes w_2\big\rangle=\operatorname{tr}(x_1x_2)\,\theta(w_1w_2) ~,
\qquad && w_1,w_2 \in W ~.
\end{aligned}\end{equation}
It is also specified that $\mathcal{V}_{\pm}=\mathfrak{g}\otimes \mathcal{V}_{\pm}^0$ where $\mathcal{V}_{\pm}^0$ are spanned by $e_\pm\in \mathcal{V}_\pm^0$ such that $\theta(e_\pm^2)$ are non-zero and $\theta(e_+e_-) = 0$.
Three important choices of commutative associative algebra are $W= \mathbb{R}[\epsilon]/\epsilon^2$, $\mathbb{C}$ and $\mathbb{R}\oplus\mathbb{R}$, which give the semi-abelian $\mathfrak{d}=\mathfrak{g}\dot{+}\mathfrak{g}^{\mathrm{ab}}$, complex $\mathfrak{g}^\mathbb{C}$ and real $\mathfrak{g} \oplus \mathfrak{g}$ Drinfel'd doubles respectively.
\unskip\footnote{Taking $W= \mathbb{R}[\epsilon]/\epsilon^2$ with $\theta(u+\epsilon v) = v$ and $e_\pm = 1\mp \epsilon$ yields the Drinfel'd double $\mathfrak{d}=\mathfrak{g}\dot{+}\mathfrak{g}^{\mathrm{ab}}$ with the bilinear form and operator $\mathcal{E}$ introduced beneath eq.~\eqref{E-action}.\vspace{3pt}}
These three examples are all discussed in more detail in~\cite{Severa:2017kcs} and we will return to them in section \ref{sec:intchoice}.

With this setup, it is shown in~\cite{Severa:2017kcs} that we can construct a map $\mathbf{p}_z$ satisfying \eqref{pcondition} by defining
\begin{equation}\label{eq:structureofpz}
\mathbf{p}_z=\operatorname{1}_\mathfrak{g}\otimes \, \mathbf{q}_z: \mathfrak{g}\otimes W\rightarrow \mathfrak{g}\otimes \mathbb{C} = \mathfrak{g}^{\mathbb{C}} ~,
\end{equation}
where the linear map $\mathbf{q}_z$ satisfies
\begin{equation}\label{qcondition}
\mathbf{q}_z: W\rightarrow \mathbb{C} ~, \qquad \mathbf{q}_z(e_+)\mathbf{q}_z(e_-)=\mathbf{q}_z(e_+e_-) ~.
\end{equation}
Rewriting this condition using $e_+e_-=a_- e_++a_+ e_-$, where $a_\pm\in \mathbb{R}$, the general solution is
\begin{equation}
\mathbf{q}_z(e_\pm)=\frac{2a_\pm}{1\pm z} ~.
\end{equation}
The map $\mathbf{p}_z:\mathfrak{d}\to \mathfrak{g}^{\mathbb{C}}$~\eqref{eq:structureofpz} then depends meromorphically on the free complex parameter $z$ as required.

The $\mathfrak{g}^{\mathbb{C}}$-valued Lax connection is then constructed by acting with $\mathbf{p}_z$ on the 1-form $\mathsf{A}$.
The flatness of $\mathsf{A}$ together with the conditions~\eqref{conditiononA} and~\eqref{pcondition} implies the flatness of $\mathbf{p}_z(\mathsf{A})$.
In the particular setup where $\mathfrak{d} = \mathfrak{g} \otimes W$ we have $\mathbf{p}_z(\mathsf{A}) = (1_{\mathfrak{g}} \otimes \mathbf{q}_z)(\mathsf{A})$.
Therefore, parametrising
\begin{equation}\label{eq:parametrisation}
\mathsf{A} = (\ell_+ \otimes e_+) d\sigma^+ + (\ell_- \otimes e_-)d\sigma^-~,
\end{equation}
where $\ell_\pm$ are functions on $\Sigma$ valued in $\mathfrak{g}$, the $\mathfrak{g}^{\mathbb{C}}$-valued Lax connection is
\begin{equation}\label{generalLax}
\begin{aligned}
\mathcal{L}(z)= \mathbf{p}_z(\mathsf{A}) = \frac{2a_+}{1+z}\ell_+d\sigma^+ +\frac{2a_-}{1-z}\ell_-d\sigma^- ~.
\end{aligned}
\end{equation}

\medskip

Let us note that in~\cite{Lacroix:2020flf} the map $\mathbf{p}_z$ was constructed for a large class of integrable sigma models, including those considered in~\cite{Severa:2017kcs}, using the formalism of 4d Chern-Simons applied to 2d sigma models~\cite{Costello:2019tri} (for a review see~\cite{Lacroix:2021iit}).
\unskip\footnote{We thank Sylvain Lacroix and Benoît Vicedo for this observation and related discussions.\vspace{3pt}}
The particular 4d Chern-Simons setup of interest has Riemann surface $\mathbb{C}\mathbf{P}^1$ with punctures and an equal number of chiral and antichiral disorder defects.
The punctures and disorder defects are encoded in the poles and zeroes respectively of a meromorphic 1-form on $\mathbb{C}\mathbf{P}^1$ that appears in the definition of the theory through the action.
To restrict to the framework of integrable non-degenerate $\mathcal{E}$-models that we consider here, i.e. without gauge symmetry, the 1-form is assumed to have a double pole at $\infty$.
At this double pole the 4d gauge field is set to vanish and the redundancy introduced when redefining the gauge field in terms of the Lax connection and group-valued field is fixed by setting the latter to the identity at $\infty$.
\unskip\footnote{The construction of integrable degenerate $\mathcal{E}$-models~\cite{Klimcik:1996np,Klimcik:2019kkf,Klimcik:2021bqm} from 4d Chern-Simons has also been studied in~\cite{Liniado:2023uoo}.
It would be interesting to generalise the construction presented here to this case.\vspace{3pt}}
In~\cite{Lacroix:2020flf} it is also shown that the Drinfel'd double $\mathfrak{d}$, called the defect Lie algebra there, has the form $\mathfrak{g}\otimes \widehat{W}$, where $\widehat{W}$ is a commutative associative algebra constructed from the poles and zeroes of the 1-form and with dimension equal to the number of zeroes, including multiplicities, of the 1-form.
This is a generalisation of the $\mathfrak{g}\otimes W$ structure discussed above.

We refer to~\cite{Lacroix:2020flf} for more detailed explanations. However, the key point is that this implies the results in the following sections that do not depend on the choice on the Drinfel'd double, only on the existence of $\mathbf{p}_z$, will hold for the large class of integrable $\mathcal{E}$-models constructed in~\cite{Lacroix:2020flf}.
Given the Drinfel'd doubles for this class take the form $\mathfrak{g}\otimes \widehat{W}$, it may also be expected that the results specific to Drinfel'd doubles of the form $\mathfrak{g}\otimes W$ can also be generalised, but we leave this for future work.

\subsection{Generalisation to the auxiliary field \texorpdfstring{$\mathcal{E}$}{E}-model}\label{sec:AFlax}

Having reviewed the construction of the Lax connection for the standard $\mathcal{E}$-model, we now turn to its generalisation in the presence of the auxiliary field.
Since the introduction of the auxiliary field modifies the structure of the equations of motion, it is not a priori clear that the arguments underlying the standard construction continue to apply.
The key step in the construction of a Lax connection for the standard $\mathcal{E}$-model is the existence of the flat 1-form $\mathsf{A}$ that decomposes according to eq.~\eqref{conditiononA}.
For the auxiliary field $\mathcal{E}$-model, the 1-form $\mathsf{A}$ now depends on the auxiliary field and does not necessarily satisfy this condition.

To generalise the construction described above, we again consider a $\mathfrak{d}$-valued 1-form $\mathsf{A}\in \Omega^{(1)}(\Sigma,\mathfrak{d})$ that we ask to be flat on-shell.
From the equation of motion for the group-valued field $l$~\eqref{E-AFsolj}, we see that if set
\begin{equation}\label{eq:Astexpressions}
\mathsf{A}_\sigma = -\partial_\sigma l l^{-1} ~, \qquad \mathsf{A}_\tau = -\mathcal{E}(2V+\mathsf{A}_\sigma) ~,
\end{equation}
then $\mathsf{A}$ is indeed flat on-shell, satisfying eq.~\eqref{eq:aflat}.
We now define
\begin{equation}\label{conditiononA-AF}
\mathsf{A}=\mathsf{A}_++\mathsf{A}_- ~, \qquad \mathsf{A}_+\in \Omega^{(1,0)}(\Sigma,\mathfrak{d})~, \quad \mathsf{A}_-\in \Omega^{(0,1)}(\Sigma,\mathfrak{d}) ~,
\end{equation}
that is, we do not assume the result of the standard $\mathcal{E}$-model that $\mathsf{A}_\pm$ are valued in $\mathcal{V}_\pm$.
Using the solution to the auxiliary field equation of motion~\eqref{eomforVAF-E} we find
\begin{equation}\label{eq:Apmexpressions}
\mathsf{A}_\pm \,\dot{=}\, (-\mathcal{E}_\pm V \mp\tfrac12\mathcal{E}_\mp E_V )d\sigma^\pm ~,
\end{equation}
where $\dot{=}$ denotes that the auxiliary field is taken on-shell.
Note that for $E(V) = 0$, i.e. $V = -\mathsf{A}_\sigma$, we recover the result of the standard $\mathcal{E}$-model~\eqref{apmstandard} with $\mathsf{A}_+\in \Omega^{(1,0)}(\Sigma,\mathcal{V}_+)$ and $\mathsf{A}_-\in \Omega^{(0,1)}(\Sigma,\mathcal{V}_-)$ as expected.

We now investigate when the flatness of $\mathsf{A}$ implies the flatness of $\tilde{\mathbf{p}}_z(\mathsf{A})$, where $\tilde{\mathbf{p}}_z$ is the analogue of the map $\mathbf{p}_z$ for the auxiliary field $\mathcal{E}$-model.
For the moment, we only take $\tilde{\mathbf{p}}_z$ to be a constant linear map $\tilde{\mathbf{p}}_z: \mathfrak{d}\to \mathfrak{g}^{\mathbb{C}}$ that depends meromorphically on a free complex parameter $z$. In particular, we do not assume it satisfies~\eqref{pcondition}.
We have
\begin{equation}\label{pflatconddecomposedAF}
\begin{aligned}
& d\tilde{\mathbf{p}}_z(\mathsf{A})+\frac12[\tilde{\mathbf{p}}_z(\mathsf{A}),\tilde{\mathbf{p}}_z(\mathsf{A})]
- \tilde{\mathbf{p}}_z(d\mathsf{A}+\frac12[\mathsf{A},\mathsf{A}])
= [\tilde{\mathbf{p}}_z(\mathsf{A}_+),\tilde{\mathbf{p}}_z(\mathsf{A}_-)] - \tilde{\mathbf{p}}_z[\mathsf{A}_+,\mathsf{A}_-] ~.
\end{aligned}
\end{equation}
Given that $\mathsf{A}$ is flat, we see that $\tilde{\mathbf{p}}_z(\mathsf{A})$ is flat if
\begin{equation}\label{tilde p cond}
[\tilde{\mathbf{p}}_z(\mathsf{A}_+),\tilde{\mathbf{p}}_z(\mathsf{A}_-)] = \tilde{\mathbf{p}}_z[\mathsf{A}_+,\mathsf{A}_-] ~.
\end{equation}
Substituting in~\eqref{eq:Apmexpressions} this becomes
\begin{equation}\label{eq:integrabilitycondition}
[\tilde{\mathbf{p}}_z(\mathcal{E}_+ V +\tfrac12\mathcal{E}_-E_V),\tilde{\mathbf{p}}_z(\mathcal{E}_- V -\tfrac12\mathcal{E}_+E_V)] = \tilde{\mathbf{p}}_z[\mathcal{E}_+V +\tfrac12\mathcal{E}_-E_V,\mathcal{E}_- V -\tfrac12\mathcal{E}_+ E_V]~.
\end{equation}
Therefore, if for a given function $E(V)$ we can find a map $\tilde{\mathbf{p}}_z$ such that this relation holds, it follows that the auxiliary field $\mathcal{E}$-model remains integrable with $\tilde{\mathbf{p}}_z(\mathsf{A})$ now playing the role of the Lax connection.

When the condition~\eqref{eq:integrabilitycondition} is satisfied, it follows from~\eqref{eq:Astexpressions} that the Lax connection takes the form
\begin{equation}
\mathcal{L}(z)= \tilde{\mathbf{p}}_z(\mathsf{A})= -\tilde{\mathbf{p}}_z(\mathcal{E}_+ V + \mathcal{E}_- (V+\mathsf{A}_\sigma)) d\sigma^+ - \tilde{\mathbf{p}}_z(\mathcal{E}_- V + \mathcal{E}_+ (V+\mathsf{A}_\sigma)) d\sigma^- ~.
\end{equation}
As for the standard $\mathcal{E}$-model, to find the Lax connection for a specific choice of $\mathfrak{b}$, we decompose $l = \hat{l}b$ for $\hat{l}\in D$ and $b \in B$.
We substitute in for $b$ using its equation of motion~\eqref{eomforB} and write the Lax connection as
\begin{equation}\label{eq:auxlax}
\mathcal{L}(z) = - \tilde{\mathbf{p}}_z\big(\mathcal{E}_+ V + \mathcal{E}_- \mathcal{P} (\mathcal{E}_+ V - \partial_+ \hat{l}\hat{l}^{-1})\big) d\sigma^+ - \tilde{\mathbf{p}}_z\big(\mathcal{E}_- V - \mathcal{E}_+ \mathcal{P} (\mathcal{E}_- V - \partial_- \hat{l}\hat{l}^{-1})\big) d\sigma^- ~.
\end{equation}
As a consistency check, if we set $E(V) = 0$, then from eq.~\eqref{eqforv} we have $\mathcal{E}_\pm V = \pm \mathcal{E}_\pm \mathcal{P}\partial_\pm \hat{l}\hat{l}^{-1}$, and substituting into~\eqref{eq:auxlax} we recover~\eqref{eq:standardlax} as expected.

Since the auxiliary field $V$ does not appear in the part of the action~\eqref{eq:actemodelgen} involving the time derivative of the group-valued field $l$, we expect the current algebra of the standard $\mathcal{E}$-model~\eqref{Poissonbracket} to continue to hold for the auxiliary field $\mathcal{E}$-model.
While we leave a full analysis for the future, this is expected to imply that again the Lax matrix satisfies a Maillet bracket~\cite{Maillet:1985ek,Maillet:1985ec} and can, in principle, be used to construct an infinite tower of commuting conserved charges. This is consistent with the recent results of~\cite{Bielli:2026ggs} where this was shown for several examples of auxiliary field sigma models.

\subsection{Integrable choices of \texorpdfstring{$\mathbf{E(V)}$}{E(V)}}\label{sec:intchoice}

In this section we investigate and present different solutions to the integrability condition~\eqref{eq:integrabilitycondition}.
For these choices of $E(V)$ the associated auxiliary field $\mathcal{E}$-model is integrable.
We incorporate and generalise many of the cases considered in the literature in recent years~\cite{Ferko:2024ali, Bielli:2024khq, Bielli:2024fnp,Ferko:2026eci, Bielli:2024ach, Bielli:2025uiv, Baglioni:2025tsc}, demonstrating that, as the standard $\mathcal{E}$-model \eqref{E-action} provides a universal framework for a large class of integrable sigma models, the auxiliary field $\mathcal{E}$-model \eqref{eq:actemodelgen} unifies the integrable auxiliary field sigma models.

\paragraph{T\textoverline{T} and higher-spin generalisations.}

An important class of solutions to the integrability condition~\eqref{eq:integrabilitycondition} is given by
\begin{equation}\label{Eintegrabilitycond}
\mathcal{E}_\pm E_V \propto \mathcal{E}_\pm V ~, \qquad \tilde{\mathbf{p}}_z =\mathbf{p}_z ~,
\end{equation}
which is satisfied if the function $E(V)$ only depends on $V$ through $V$ and $\mathcal{E}V$.
This class includes functions $E(V)$ that depend on $V$ through the variable $\nu$ defined as
\begin{equation}\label{nudefndouble}
\nu=\big\langle V,\mathcal{E}_+V\big\rangle\big\langle V,\mathcal{E}_-V\big\rangle ~,
\end{equation}
since $\mathcal{E}_\pm E_V = -2 E_\nu \big\langle \mathcal{E}_\mp V,\mathcal{E}_\mp V\big\rangle \, \mathcal{E}_\pm V \propto \mathcal{E}_\pm V.$
\unskip\footnote{The 1-form $\mathsf{A}$ can be written as $\mathsf{A} = \bar{\mathsf{A}}
^{(+)} + \bar{\mathsf{A}}^{(-)}$ where $\bar{\mathsf{A}}^{(\pm)} \in \mathcal{V}_\pm$.
Doing so we find $\bar{\mathsf{A}}
^{(\pm)} =\mathcal{E}_\pm V(-d\sigma^\pm + 2E_\nu\langle V,\mathcal{E}_\mp V\rangle d\sigma^\mp)$. We can then formally perform a field-dependent change of light-cone coordinates such that $\bar{\mathsf{A}}^{(\pm)}$ are proportional to new light-cone coordinates $d\Sigma^\pm$.
This is similar in spirit to the construction of~\cite{Sakamoto:2025hwi} and in these coordinates the condition \eqref{conditiononA} would become manifest. Note, however, that T\textoverline{T} is the only deformation in this family such that $d\Sigma^\pm$ can actually be integrated in terms of $d\sigma^\pm$, see, e.g.,~\cite{Sakamoto:2025hwi, Baglioni:2026mii}.\vspace{3pt}}
In section~\ref{sec:pcmafemodel}, we introduced a parametrisation for $V$ valued in the double $\mathfrak{g}\dot{+}\mathfrak{g}^{\mathrm{ab}}$ for which
\begin{equation}
\nu =
\operatorname{tr}(v_+v_+)\operatorname{tr}(v_-v_-) ~.
\end{equation}
In general, we can parametrise $V$ such that an analogous expression holds for any Drinfel'd double by taking $\mathcal{E}_\pm V$ to only depend on $v_\pm$ and normalising appropriately. Such functions $E(\nu)$ generate the T\textoverline{T} deformation and its generalisations, see, e.g.,~\cite{Ferko:2024ali,Bielli:2024ach}. Two such examples are the T\textoverline{T} and the root-T\textoverline{T} deformations, corresponding to~\cite{Bielli:2024ach}
\begin{equation}
E(\nu)= \Bigl(-\frac{3}{8 \lambda} {}_3F_2\bigl(-\frac{1}{2},-\frac{1}{4} ,\frac{1}{4} ; \frac{1}{3} ,\frac{2}{3} ; -\frac {256}{27}\lambda^2 \nu\bigl)-1\Bigl) ~,
\end{equation}
and~\cite{Ferko:2024ali}
\begin{equation}
E(\nu)= \tanh{\frac{\gamma}{2}}\sqrt{\nu} ~,
\end{equation}
respectively. We can also construct the higher-spin deformations of~\cite{Bielli:2024ach,Bielli:2025uiv}, see also~\cite{Evans:1999mj,Lacroix:2017isl}, by taking $E(V)$ to be a function of $\mathsf{P}^{(s)}(\mathcal{E}_+ V) \mathsf{Q}^{(s)}(\mathcal{E}_- V)$ where $\mathsf{P}^{(s)}$ and $\mathsf{Q}^{(s)}$ are ad-invariant monomials of degree $s$.

\paragraph{More general solutions.}

Let us introduce an operator $\mathcal{O}:\mathfrak{d}\to\mathfrak{d}$ that satisfies $\mathcal{O}^2 = 1$ and $\mathcal{O}\mathcal{E} = -\mathcal{E}\mathcal{O}$.
In particular, this means that $\mathcal{O}\mathcal{E}_\pm = -\mathcal{E}_\mp\mathcal{O}$ and $\mathcal{O}: \mathcal{V}_\pm \to \mathcal{V}_\mp$.
We ask what happens if we take
\begin{equation}\begin{split}\label{eq:startingpoint}
\mathcal{E}_\pm E_V &= \pm2\beta_\pm \mathcal{E}_\pm \mathcal{O}V \pm2\alpha_\pm \mathcal{E}_\pm V \\ & = \mp2\beta_\pm \mathcal{O}\mathcal{E}_\mp V \pm2\alpha_\pm \mathcal{E}_\pm V ~,
\end{split}\end{equation}
so that the integrability condition~\eqref{eq:integrabilitycondition} reads
\begin{equation}\label{eq:ic1}\begin{split}&
[\tilde{\mathbf{p}}_z(\mathcal{E}_+ V +\beta_- \mathcal{O}\mathcal{E}_+ V - \alpha_- \mathcal{E}_- V),\tilde{\mathbf{p}}_z(\mathcal{E}_- V + \beta_+ \mathcal{O}\mathcal{E}_- V -\alpha_+ \mathcal{E}_+ V)] \\& \qquad = \tilde{\mathbf{p}}_z[\mathcal{E}_+ V +\beta_- \mathcal{O}\mathcal{E}_+ V - \alpha_- \mathcal{E}_- V,\mathcal{E}_- V + \beta_+ \mathcal{O}\mathcal{E}_- V -\alpha_+ \mathcal{E}_+ V] ~.
\end{split}\end{equation}
We do not a priori demand that $\alpha_\pm$ and $\beta_\pm$ are constant, i.e. they can be scalar functions of $V$.
To satisfy the condition~\eqref{eq:ic1} we assume an ansatz
\begin{equation}\label{eq:ansatz}
\tilde{\mathbf{p}}_z(\mathcal{E}_\pm V) = \mathbf{p}_z(\gamma_\pm\mathcal{E}_\pm V + \delta_\pm \mathcal{O}\mathcal{E}_\pm V) ~,
\end{equation}
where $\gamma_\pm$ and $\delta_\pm$ are required to be constant since both $\mathbf{p}_z$ and $\tilde{\mathbf{p}}_z$ are defined to be constant linear maps.
Note that, since $\mathcal{O}\mathcal{E}_\pm = -\mathcal{E}_\mp\mathcal{O}$, this implies
\begin{equation}
\tilde{\mathbf{p}}_z(\mathcal{O}\mathcal{E}_\pm V) = \mathbf{p}_z(\gamma_\mp\mathcal{O}\mathcal{E}_\pm V + \delta_\mp \mathcal{E}_\pm V) ~.
\end{equation}

Substituting this ansatz into the left-hand side of~\eqref{eq:ic1}, we demand that the $\mathbf{p}_z(\mathcal{E}_+\,\cdot\,)$ component in the first entry of the commutator is proportional to the $\mathbf{p}_z(\mathcal{E}_+\,\cdot\,)$ component in the second entry, which implies that the $\mathbf{p}_z(\mathcal{E}_+\,\cdot\,)$ components commute.
We also demand a similar condition for the $\mathbf{p}_z(\mathcal{E}_-\,\cdot\,)$ components ensuring they commute.
These proportionality conditions imply
\begin{equation}
\frac{\gamma_\pm + \beta_\mp \delta_\mp}{\alpha_\mp \delta_\mp} = \frac{\alpha_\pm \gamma_\pm}{\beta_\pm \gamma_\pm + \delta_\mp} ~,
\end{equation}
and the left-hand side becomes
\begin{equation}\begin{split}\label{eq:lhs}
\mathbf{p}_z\Big(&\big[(\gamma_++\beta_-\delta_-)\mathcal{E}_+ V - \alpha_- \delta_- \mathcal{O}\mathcal{E}_- V, (\gamma_-+\beta_+\delta_+)\mathcal{E}_- V - \alpha_+ \delta_+ \mathcal{O}\mathcal{E}_+ V\big]
\\ & \quad-\big[\alpha_+ \gamma_+\mathcal{E}_+ V - (\beta_+\gamma_++\delta_-) \mathcal{O}\mathcal{E}_- V, \alpha_- \gamma_-\mathcal{E}_- V - (\beta_-\gamma_-+\delta_+) \mathcal{O}\mathcal{E}_+ V\big]\Big) ~,
\end{split}\end{equation}
where we have used that $\mathbf{p}_z$ satisfies the property~\eqref{pcondition}.

For the right-hand side, we insert $1= \tfrac12(\mathcal{E}_+ - \mathcal{E}_-)$ and use the ansatz~\eqref{eq:ansatz} to give
\begin{equation}\label{eq:rhs}
\mathbf{p}_z\Big(\frac12 (\gamma_+\mathcal{E}_+ +\delta_+\mathcal{O}\mathcal{E}_+ -\gamma_-\mathcal{E}_- -\delta_- \mathcal{O}\mathcal{E}_-\big) [\mathcal{E}_+ V +\beta_- \mathcal{O}\mathcal{E}_+ V - \alpha_- \mathcal{E}_- V,\mathcal{E}_- V + \beta_+ \mathcal{O}\mathcal{E}_- V -\alpha_+ \mathcal{E}_+ V]\Big) ~.
\end{equation}
Since, accounting for the dependence on $z$, the map $\mathbf{p}_z$ is invertible we can equate the arguments of eqs.~\eqref{eq:lhs} and~\eqref{eq:rhs}.

To proceed further, we consider specific choices of Drinfel'd doubles, in particular, those of the form $\mathfrak{d} = \mathfrak{g}\otimes W$ that were introduced in section~\ref{sec:laxemodel}.
We treat the three cases $W = \mathbb{R}[\epsilon]/\epsilon^2$, $\mathbb{C}$ and $\mathbb{R}\oplus\mathbb{R}$ simultaneously by introducing a parameter $\varsigma$ such that
\unskip\footnote{Note that $\varsigma = -c^2$, where $c = 0,i,1$ is the standard parameter that distinguishes the semi-abelian, complex and real Drinfel'd doubles.\vspace{3pt}}
\begin{equation}\begin{aligned}\label{eq:varsigma}
& W = \mathbb{R}[\epsilon]/\epsilon^2 ~, \qquad && \varsigma = 0 ~,
\\
& W = \mathbb{C} ~, \qquad && \varsigma = 1 ~,
\\
& W = \mathbb{R}\oplus\mathbb{R} ~, \qquad && \varsigma = -1 ~,
\end{aligned}
\end{equation}
and choose the bilinear form in~\eqref{eq:combilinear} to be
\unskip\footnote{In all three cases $\theta$ can be generalised to depend on a linear combination of $v$ and $u$~\cite{Severa:2017kcs}. As discussed in~\cite{Severa:2017kcs}, for $W = \mathbb{R}[\epsilon]/\epsilon^2$, the subalgebra $\mathfrak{g}^{\mathrm{ab}}$ remains Lagrangian and integrating out the corresponding degrees of freedom yields the PCM plus WZ term, while the subalgebra $\mathfrak{g}$ is only Lagrangian when the dependence on $u$ is trivial.
For $W = \mathbb{C}$ and $W = \mathbb{R}\oplus\mathbb{R}$, a non-trivial dependence on $u$ can be used to construct the Yang-Baxter deformation of the PCM plus WZ term, see, e.g.,~\cite{Klimcik:2017ken,Hoare:2020mpv}.\vspace{3pt}}
\begin{equation}\begin{aligned}\label{eq:bilinear2}
& W = \mathbb{R}[\epsilon]/\epsilon^2 ~, \qquad && \theta(u+\epsilon v) = v ~,
\\
& W = \mathbb{C} ~, \qquad && \theta(u+i v) = \eta^{-1} v ~,
\\
& W = \mathbb{R}\oplus\mathbb{R} ~, \qquad && \theta(u+v,u-v) = \eta^{-1} v ~,
\end{aligned}
\end{equation}
where $\eta$ is a free real parameter.
\unskip\footnote{Note that $\eta$ could also be introduced in the bilinear form for $W = \mathbb{R}[\epsilon]/\epsilon^2$, however, it can be set to 1 by an algebra automorphism.\vspace{3pt}}
We define the operators $\mathcal{E} = 1_{\mathfrak{g}}\otimes \mathbf{e}$ and $\mathcal{O} = 1_{\mathfrak{g}} \otimes \mathbf{o}$ to be
\begin{equation}\begin{aligned}\label{eq:eando}
& W = \mathbb{R}[\epsilon]/\epsilon^2 ~, \qquad && \mathbf{e}(u+\epsilon v) = -v - \epsilon u ~, && \hspace{-100pt} \mathbf{o}(u+\epsilon v) = -u + \epsilon v ~,
\\
& W = \mathbb{C} ~, \qquad && \mathbf{e}(u+i v) = -\eta^{-1} v - i \eta u ~, && \hspace{-100pt} \mathbf{o}(u+iv) = -u +iv ~,
\\
& W = \mathbb{R}\oplus\mathbb{R} ~, \qquad && \mathbf{e}(u+v,u-v) = (-\eta^{-1} v -\eta u, - \eta^{-1} v + \eta u) ~, \qquad &&
\\ & && \mathbf{o}(u+v,u-v) = (-u+v,-u-v) ~, &&
\end{aligned}
\end{equation}
and, when needed, our choice of bases for $W$ will be given by~\cite{Severa:2017kcs}
\begin{equation}\begin{aligned}\label{eq:epm}
& W = \mathbb{R}[\epsilon]/\epsilon^2 ~, \qquad && e_\pm=1\mp \epsilon~,
\\
& W = \mathbb{C} ~, \qquad && e_\pm=\frac{1\mp i \eta}{\sqrt{1+\eta^2}} ~,
\\
& W = \mathbb{R}\oplus\mathbb{R} ~, \qquad && e_+=\Bigl(1,\frac{1-\eta}{1+\eta}\Bigl)~,\quad e_-=\Bigl(\frac{1-\eta}{1+\eta},1\Bigl)~.
\end{aligned}
\end{equation}

Now equating eqs.~\eqref{eq:lhs} and~\eqref{eq:rhs} we find two branches of solutions for $\gamma_\pm$ and $\delta_\pm$.
Choosing the branch for which $\tilde{\mathbf{p}}_z = \mathbf{p}_z$ when $\alpha_\pm = \beta_\pm = 0$ gives
\begin{equation}\label{eq:gamdelsol}
\begin{aligned}
& \gamma_+ + \gamma_- + \delta_+ + \delta_- = \frac{2 (\mathsf{a}^{-1} + \varsigma \eta^2 \mathsf{a}) }{(1+\varsigma\eta^2)\sqrt{1+\mathsf{b}^2}}~, &&\gamma_+ - \gamma_- - \delta_+ + \delta_- = \frac{2 \mathsf{b}(\mathsf{a}^{-1} - \varsigma \eta^2 \mathsf{a})}{(1+\varsigma\eta^2)(1+\mathsf{b}^2)}~,
\\&
\gamma_+ + \gamma_- - \delta_+ - \delta_- = \frac{2 (1 + \varsigma \eta^2 \mathsf{a}^2+2\mathsf{b}^2 ) }{(1+\varsigma\eta^2)(1+\mathsf{b}^2)}~, && \gamma_+ - \gamma_- + \delta_+ - \delta_- = \frac{4 \mathsf{b} }{(1+\varsigma\eta^2)\sqrt{1+\mathsf{b}^2}}~.
\end{aligned}
\end{equation}
where
\unskip\footnote{Here we assume that $\alpha_\pm$ and $\beta_\pm$ are in a neighbourhood of zero such that $(1\pm\beta_+)(1\pm\beta_-)-\alpha_+\alpha_- > 0$, hence $\mathsf{a} > 0$ and $\mathsf{b} \in \mathbb{R}$.\vspace{3pt}}
\begin{equation}\begin{split}
& \mathsf{a} =\sqrt{\frac{(1+\beta_+)(1+\beta_-)-\alpha_+\alpha_-}{(1-\beta_+)(1-\beta_-)-\alpha_+\alpha_-}}
~, \\ &
\mathsf{b}=\frac{\beta_+-\beta_-}{\sqrt{((1+\beta_+)(1+\beta_-)-\alpha_+\alpha_-)((1-\beta_+)(1-\beta_-)-\alpha_+\alpha_-)}} ~.
\end{split}\end{equation}
Note that for $\varsigma = 0$, $\eta$ drops out of the solution~\eqref{eq:gamdelsol} in agreement with the fact that $\eta$ is set to 1 in this case, see eqs.~\eqref{eq:bilinear2} and~\eqref{eq:eando}.

Generically, the requirement that $\gamma_\pm$ and $\delta_\pm$ are constant implies that $\mathsf{a}$ and $\mathsf{b}$ are too.
This gives two constraints on the four variables $\alpha_\pm$ and $\beta_\pm$.
If we consider the special case $\beta_\pm = 0$, so that $\mathcal{E}_\pm E_V \propto \mathcal{E}_\pm V$, we find that
$\mathsf{a}=1$ and $\mathsf{b}=0$ are automatically constant, with no further constraints needed on $\alpha_\pm$.
The solution~\eqref{eq:gamdelsol} reduces to $\gamma_\pm = 1$ and $\delta_\pm = 0$ and the auxiliary field $\mathcal{E}$-model is integrable with $\tilde{\mathbf{p}}_z = \mathbf{p}_z$ for any $\alpha_\pm$.
This recovers the above result in the discussion of T\textoverline{T} and higher-spin generalisations.

\medskip

Given that we have found an $E_V$ and $\tilde{\mathbf{p}}_z$ that satisfy the integrability condition~\eqref{eq:integrabilitycondition}, we can now try to construct functions $E(V)$ that satisfy eq.~\eqref{eq:startingpoint}.
We will not provide a full answer to whether this is always possible, but an interesting choice is $\beta_+ = \beta_- = \beta$, for which $\mathsf{b}$ = 0 and we just require that $\mathsf{a}$ is a constant where\footnote{Note that here $\mathsf{a}$ corresponds to $a^{-1}$ presented in~\cite{Baglioni:2025tsc}, where it is also suggested that for the case of PCM, the presence of the parameter $a$ can be interpreted as a marginal, current-current $\mathrm{J\bar{J}}$-deformation.\vspace{3pt}}
\begin{equation}\label{eq:consta}
\mathsf{a}=\sqrt{\frac{(1+\beta)^2 - \alpha_+\alpha_-}{(1-\beta)^2 - \alpha_+\alpha_-}} ~.
\end{equation}
In this case we can construct a class of functions $E(V)$ that satisfy~\eqref{eq:startingpoint}.
The choice of bilinear form~\eqref{eq:bilinear2} implies that the operator $\mathcal{O}$ is antisymmetric, hence $ \mathcal{O}\mathcal{E} $ is symmetric.
We can therefore take $E(V)$ to depend on $V$ through the variables $\nu$ and $p$ defined as
\begin{equation}
\nu = \langle V,\mathcal{E}_+V\rangle\langle V,\mathcal{E}_-V\rangle ~, \qquad
p = \langle V,\mathcal{O}\mathcal{E} V \rangle ~.
\end{equation}

Parametrising $V$ as
\begin{equation}\begin{aligned}\label{eq:exprforv}
& W = \mathbb{R}[\epsilon]/\epsilon^2 ~, \qquad && V = v_\sigma - \epsilon v_\tau ~,
\\
& W = \mathbb{C} ~, \qquad && V = v_\sigma - i \eta v_\tau ~,
\\
& W = \mathbb{R}\oplus\mathbb{R} ~, \qquad && V = (v_\sigma -\eta v_\tau,v_\sigma + \eta v_\tau) ~,
\end{aligned}
\end{equation}
we see that
\begin{equation}
\langle V,\mathcal{E}_\pm V\rangle = - \operatorname{tr}(v_\pm v_\pm) ~, \qquad
\langle V, \mathcal{O}\mathcal{E} V \rangle = \operatorname{tr}(v_+ v_-) ~,
\end{equation}
hence $\nu = \operatorname{tr}(v_+ v_+)\operatorname{tr}(v_- v_-)$ and $p=\operatorname{tr}(v_+ v_-)$.
Therefore, we are considering the class of auxiliary field sigma models discussed in~\cite{Baglioni:2025tsc}.
\unskip\footnote{Note that here $p$ is defined to be $\operatorname{tr}(v_+v_-)$ not only for PCM, but for all models. This is different to what was considered in~\cite{Baglioni:2025tsc}, where $p=\operatorname{tr}(v_-{O}_-{O}_+^{-1}v_+)$, with $O_\pm=\frac{1}{1\pm M}$ such that $M=\operatorname{ad}_\phi$ for the non-abelian T-dual and $M=\eta \mathcal{R}_g$ for the YB-deformation.\vspace{3pt}}

Computing $E_V$, we find
\begin{equation}
\beta = - E_p ~, \qquad \alpha_\pm = 2 E_\nu \langle V,\mathcal{E}_\mp V\rangle ~, \qquad \alpha_+ \alpha_- = 4\nu E_\nu^2 = E_{\sqrt{\nu}}^2 ~.
\end{equation}
Substituting these relations into eq.~\eqref{eq:consta}, we recover the integrability condition, which is a PDE for $E(\nu,p)$, found in~\cite{Baglioni:2025tsc}.
Therefore, the problem of constructing a function $E(V)$ satisfying the
condition \eqref{eq:startingpoint} reduces to solving this PDE.
In~\cite{Baglioni:2025tsc} this condition was found for the PCM, i.e. the Drinfel'd double $\mathfrak{g} \dot{+} \mathfrak{g}^{\text{ab}}$ with $\mathfrak{b} =\mathfrak{g}^{\text{ab}}$.
Here we generalise that result to general auxiliary field sigma models with $E(V) = E(\nu,p)$ and doubles of the form $\mathfrak{g} \otimes W$ with the bilinear form defined in eqs.~\eqref{eq:combilinear} and \eqref{eq:bilinear2}.

\subsection{Lax connection and Poisson bracket}

To conclude, let us look in more detail at the structure of the Lax connection and the Poisson bracket of the Lax matrix for the solutions of the integrability condition~\eqref{eq:integrabilitycondition} discussed above.
In particular, we will focus on Drinfel'd doubles of the form $\mathfrak{d} = \mathfrak{g}\otimes W$ and parametrise
\begin{equation}\label{eq:aparam}
\mathsf{A} = (\ell_+ \otimes e_+ + \may_+ \otimes e_-) d\sigma^+ + (\ell_- \otimes e_- + \may_- \otimes e_+)d \sigma^- ~,
\end{equation}
where $\ell_\pm$ and $\may_\pm$ are functions on $\Sigma$ valued in $\mathfrak{g}$.

\medskip

As we have seen, there is an important class of functions $E(V)$, those which satisfy~\eqref{Eintegrabilitycond}, for which the map $\tilde{\mathbf{p}}_z = \mathbf{p}_z$ solves~\eqref{eq:integrabilitycondition}.
For such functions, we can use the known solution of eq.~\eqref{qcondition} from~\cite{Severa:2017kcs} to find that the $\mathfrak{g}^\mathbb{C}$-valued Lax connection is
\begin{equation}\label{Lax}
\mathcal{L}(z) = \mathbf{p}_z(\mathsf{A}) = \Big(\frac{2a_+}{1+z}\ell_+ + \frac{2a_-}{1-z} \may_+\Big) d\sigma^+
+ \Big(\frac{2a_-}{1-z}\ell_- + \frac{2a_+}{1+z} \may_-\Big) d\sigma^- ~.
\end{equation}
To compare to the results of~\cite{Bielli:2026ggs}, building on earlier work~\cite{Brezin:1979am}, we can rewrite the Lax connection in the form
\unskip\footnote{Our convention for the Hodge star is $\star d\sigma^\pm = \pm d\sigma^\pm$.\vspace{3pt}}
\begin{equation}\label{YangianpaperLax}
\mathcal{L}(z)=\frac{J - z\star \mathcal{J}}{1-z^2} ~.
\end{equation}
As explained in~\cite{Ferko:2024ali}, for this Lax connection to be flat on-shell requires the currents $J$ and $\mathcal{J}$ to be flat and conserved respectively, and
\begin{equation}\label{eq:twocommutators}
\begin{aligned}
~[\mathcal{J}_+,\mathcal{J}_-]\,\dot{=}\,[J_+,J_-] ~,\qquad [J_+,\mathcal{J}_-]\,\dot{=}\,[\mathcal{J}_+,J_-] ~,
\end{aligned}
\end{equation}
which we can also write as
\begin{equation}\label{eq:commutators}
[J_\pm+\mathcal{J}_\pm , J_\mp - \mathcal{J}_\mp] \,\dot{=}\, 0 ~,
\end{equation}
i.e., these commutators should vanish if we take the auxiliary field on-shell.

Writing eq.~\eqref{Lax} in the form~\eqref{YangianpaperLax} we find
\begin{equation}\label{J and curly J}
J_\pm = 2a_\pm \ell_\pm + 2a_\mp \may_\pm ~,
\qquad
\mathcal{J}_\pm = 2a_\pm \ell_\pm - 2 a_\mp \may_\pm ~.
\end{equation}
Comparing eqs.~\eqref{eq:Apmexpressions} and~\eqref{eq:aparam}, in agreement with the observations in~\cite{Bielli:2026ggs}, we see that
\begin{equation}
(J_\pm + \mathcal{J}_\pm) \otimes e_\pm \,\dot{=} - 4 a_\pm \mathcal{E}_\pm V ~,
\qquad
(J_\pm - \mathcal{J}_\pm) \otimes e_\mp \,\dot{=} \mp 4 a_\mp \mathcal{E}_\mp E_V ~,
\end{equation}
hence for $E(V) = 0$, we have $\mathcal{J}_\pm \,\dot{=}\, J_\pm$.
This also implies that eq.~\eqref{eq:commutators} is satisfied for functions $E(V)$ with the property~\eqref{Eintegrabilitycond}.
In~\cite{Bielli:2026ggs} it was shown that the existence of the pair of currents $J$ and $\mathcal{J}$ can be used to construct an underlying classical Yangian Poisson algebra.

\medskip

Let us now turn to the setup starting with~\eqref{eq:startingpoint}, for which $\tilde{\mathbf{p}}_z\neq \mathbf{p}_z$.
In particular, we focus on the case $\beta_+ = \beta_-$, hence $\mathsf{b} = 0$ in eq.~\eqref{eq:gamdelsol}.
To generalise the construction of~\cite{Severa:2017kcs}, we observe that the structure of $\mathbf{p}_z$~\eqref{eq:structureofpz}, the relation between $\tilde{\mathbf{p}}_z$ and $\mathbf{p}_z$~\eqref{eq:ansatz} and the definition of the operators $\mathcal{E}$ and $\mathcal{O}$~\eqref{eq:eando} imply that $\tilde{\mathbf{p}}_z$ can also be written in the form
\begin{equation}
\tilde{\mathbf{p}}_z=\operatorname{1}_\mathfrak{g}\otimes \, \tilde{\mathbf{q}}_z: \mathfrak{g}\otimes W\rightarrow \mathfrak{g}\otimes \mathbb{C} = \mathfrak{g}^{\mathbb{C}}~,
\end{equation}
with $\tilde{\mathbf{q}}_z: W\rightarrow \mathbb{C}$.
Upon rewriting the condition \eqref{eq:ic1} in terms of the map $\tilde{\mathbf{q}}_z$ and fixing the relative normalisation of $e_\pm$ such that $\mathbf{o}(e_\pm) = - e_\mp$, we obtain
\begin{equation}\label{q_condition_a}
\begin{split}
&\tilde{\mathbf{q}}_z(e_+e_-)-\tilde{\mathbf{q}}_z(e_+)\tilde{\mathbf{q}}_z(e_-)=\frac{(1-\mathsf{a}^2)}{2(1+\mathsf{a}^2)}\Big(\tilde{\mathbf{q}}_z(e_+)^2+\tilde{\mathbf{q}}_z(e_-)^2-\tilde{\mathbf{q}}_z(e_+^2)-\tilde{\mathbf{q}}_z(e_-^2)\Big)~,
\end{split}
\end{equation}
where $\mathsf{a}$ is the constant defined in \eqref{eq:consta}.
As expected, for $\mathsf{a}=1$ we recover the condition imposed in~\cite{Severa:2017kcs}.
Performing the change of basis
\begin{equation}\label{et_basis change}
\tilde{e}_\pm = e_\pm+ \frac{1-\mathsf{a}}{1+\mathsf{a}} e_\mp~,
\end{equation}
the above equation for $\tilde{\mathbf{q}}_z$ simplifies to
\begin{equation}
\tilde{\mathbf{q}}_z(\tilde{e}_+\tilde{e}_-)=\tilde{\mathbf{q}}_z(\tilde{e}_+)\tilde{\mathbf{q}}_z(\tilde{e}_-)~.
\end{equation}
We can now follow the construction of~\cite{Severa:2017kcs} and use $\tilde{e}_+\tilde{e}_-=\tilde{a}_-\tilde{e}_++\tilde{a}_+\tilde{e}_-$ where $\tilde{a}_\pm\in\mathbb{R}$, to write the general solution as
\begin{equation}\label{tilde q cond}
\tilde{\mathbf{q}}_z(\tilde e_\pm) =\frac{2\tilde{a}_\pm}{1\pm z} ~.
\end{equation}
We can also change basis in the parametrisation of $\mathsf{A}$~\eqref{eq:aparam} and write
\begin{equation}\label{tilde A}
\mathsf{A}= (\tilde{\ell}_+ \otimes \tilde{e}_+ + \tilde{\may}_+ \otimes \tilde{e}_-) d\sigma^+ + (\tilde{\ell}_- \otimes \tilde{e}_- + \tilde{\may}_- \otimes \tilde{e}_+)d \sigma^- ~,
\end{equation}
resulting in the Lax connection
\begin{equation}\label{tilde Lax}
\mathcal{L}(z)= \Big(\frac{2\tilde{a}_+}{1+z}\tilde{\ell}_+ + \frac{2\tilde{a}_-}{1-z} \tilde{\may}_+\Big) d\sigma^+
+ \Big(\frac{2\tilde{a}_-}{1-z}\tilde{\ell}_- + \frac{2\tilde{a}_+}{1+z} \tilde{\may}_-\Big) d\sigma^- ~.
\end{equation}

From this point on, we restrict to the bilinear form, operators $\mathcal{E}$ and $\mathcal{O}$ and bases for $W$ given in~\eqref{eq:bilinear2}, \eqref{eq:eando} and~\eqref{eq:epm}.
In particular, these bases all enjoy the property
\begin{equation}
e_+ e_-=a_1(e_++e_-)~, \qquad e_\pm^2=a_2 e_\pm-a_1 e_\mp~,
\end{equation}
which implies
\begin{equation}
\tilde a_+=\tilde a_- = \frac{(1+3\mathsf{a}^2)a_1 + (1-\mathsf{a}^2)a_2}{2(1+\mathsf{a})} ~.
\end{equation}
Similarly to eq.~\eqref{YangianpaperLax}, we can rewrite the Lax connection~\eqref{tilde Lax} in the form
\begin{equation}\label{Yangianpaper tilde Lax}
\mathcal{L}(z)=\frac{{\tilde J} - z\star {\tilde{\mathcal{J}}}}{1-z^2} ~,
\end{equation}
where
\begin{equation}
\tilde J_\pm = 2\tilde a_1(\tilde{\ell}_\pm + \tilde{\may}_\pm) ~,
\qquad
\tilde{\mathcal{J}}_\pm = 2\tilde a_1(\tilde{\ell}_\pm - \tilde{\may}_\pm) ~,
\end{equation}
are now the flat and conserved currents respectively.
Rewriting in terms of the original parametrisation~\eqref{eq:aparam}, we find
\begin{equation}
\tilde J_\pm = \Big(\frac{1+3\mathsf{a}^2}{4}+\frac{a_2}{a_1}\frac{1-\mathsf{a}^2}{4}\Big) J_\pm ~,
\qquad
\tilde{\mathcal{J}}_\pm = \frac1{\mathsf{a}} \Big(\frac{1+3\mathsf{a}^2}{4}+\frac{a_2}{a_1}\frac{1-\mathsf{a}^2}{4}\Big)\mathcal{J}_\pm ~,
\end{equation}
where $J_\pm$ and $\mathcal{J}_\pm$ are defined as in eq.~\eqref{J and curly J}.
We see that the effect of the operator $\mathcal{O}$ is to rescale the currents.
Moreover, the rescaling of the current $\mathcal{J}$ has an additional factor of $\mathsf{a}^{-1}$ compared to the rescaling of the current $J$, in agreement with the results of~\cite{Baglioni:2025tsc}.
\unskip\footnote{In the case of $W = \mathbb{R}[\epsilon]/\epsilon^2$, we have $\frac{a_2}{a_1} = 3$, hence $\tilde J_\pm = J_\pm$ and $\tilde{\mathcal{J}}_\pm = \mathsf{a}^{-1} \mathcal{J}_\pm$.\vspace{3pt}}

We can also obtain the Poisson bracket of the Lax matrix by acting on the current algebra~\eqref{Poissonbracket}, which continues to hold for the auxiliary field $\mathcal{E}$-model, with $\tilde{\mathbf{p}}_z \otimes \tilde{\mathbf{p}}_w$.
The Poisson bracket of the Lax matrix is expected to take the form of a non-ultralocal Maillet bracket~\cite{Maillet:1985ek}
\begin{equation}\begin{split}\label{Poisson_g}
\{\mathcal L_{\sigma \mathbf{\underline{1}}}(\sigma;z),\mathcal L_{\sigma \mathbf{\underline{2}}}(\sigma';w)\}=\Bigl([r_\mathbf{\underline{12}}(z,w),\mathcal L_{\sigma \mathbf{\underline{1}}}(\sigma;z)]&-[r_\mathbf{\underline{21}}(w,z),\mathcal L_{\sigma \mathbf{\underline{2}}}(\sigma;w)]\Bigl)\,\delta(\sigma-\sigma')
\\ & -(r_\mathbf{\underline{12}}(z,w)+r_\mathbf{\underline{21}}(w,z))\,\delta'(\sigma-\sigma')~,
\end{split}
\end{equation}
which is valued in $\mathfrak g\otimes\mathfrak g$. The $r$-matrix is given by
\begin{equation}
r_{\mathbf{\underline{12}}}(z,w)=C^{\mathfrak{g}}_{\mathbf{\underline{12}}}\frac{\varphi^{-1}(w)}{z-w} \in\mathfrak g\otimes\mathfrak g ~,
\end{equation}
where the split quadratic Casimir for $\mathfrak g$ is $C^{\mathfrak{g}}_{\mathbf{\underline{12}}}=\gamma_{ab} t^a\otimes t^b\in\mathfrak g\otimes\mathfrak g$ where $t^a$ is a basis for $\mathfrak g$ and $\gamma^{ab}$ is the inverse of $\gamma_{ab}=\operatorname{tr}(t_at_b)$.
The function $\varphi(w)$ is known as the twist function and characterises different classes of models~\cite{Maillet:1985ec,Reyman:1988sf,Sevostyanov:1995hd,Vicedo:2010qd}.

To make contact with the Poisson bracket~\eqref{Poisson_g}, we map the current algebra \eqref{Poissonbracket} from the Drinfel'd double $\mathfrak{d}$ to $\mathfrak{g}$ using $\tilde{\mathbf{p}}_z\otimes\tilde{\mathbf{p}}_w$
\begin{equation}\label{eq:tildepz_bracket}
\tilde{\mathbf{p}}_z\otimes\tilde{\mathbf{p}}_w\{ \mathsf{A}_{\sigma\mathbf{\underline{1}}}(\sigma), \mathsf{A}_{\sigma\mathbf{\underline{2}}}(\sigma') \}
= \tilde{\mathbf{p}}_z\otimes\tilde{\mathbf{p}}_w[C_{\mathbf{\underline{12}}}, \mathsf{A}_{\sigma\mathbf{\underline{1}}}(\sigma) ] \delta(\sigma-\sigma')
+ \tilde{\mathbf{p}}_z\otimes\tilde{\mathbf{p}}_w (C_{\mathbf{\underline{12}}})\, \delta'(\sigma-\sigma') ~.
\end{equation}
From the bilinear form on the double $\mathfrak d=\mathfrak g\otimes W$ given in eq.~\eqref{eq:combilinear}, the Casimir of $\mathfrak{d}$ factorises into the Casimir of $\mathfrak g$ and that of $W$
\begin{equation}
C_{\mathbf{\underline{12}}}=\gamma^{ab}\,k^{ij}\,(t_a\otimes e_i)\otimes(t_b\otimes e_j)=k^{ij}\,C^{\mathfrak{g}}_{\mathbf{\underline{12}}}\,(e_i\otimes e_j) ~ ,
\end{equation}
where $k^{ij}$ is the inverse of $k_{ij}=\theta(e_ie_j)$ and in the bases~\eqref{eq:epm} we have $k^{\pm\pm}=1/\theta(e_\pm^2)$ and $k^{\pm\mp} = 0$.
Moreover, we have $k^{++} = - k^{--} = k$.
Therefore, the action of $\tilde{\mathbf{p}}_z\otimes\tilde{\mathbf{p}}_w$ on $C_{\mathbf{\underline{12}}}$ can be written as
\begin{equation}\begin{split}\label{general_C12}
& \tilde{\mathbf{p}}_z\otimes \tilde{\mathbf{p}}_w(C_{\mathbf{\underline{12}}})
\\ & \quad =C^{\mathfrak{g}}_{\mathbf{\underline{12}}} k \Big(\frac{(1+3\mathsf{a}^2)a_1 + (1-\mathsf{a}^2)a_2}{2}\Big)^2
\frac{(1-\mathsf{a}^{-1}z)(1-\mathsf{a}^{-1}w)-(1+\mathsf{a}^{-1}z)(1+\mathsf{a}^{-1}w)}{(1-z^2)(1-w^2)} ~.
\end{split}\end{equation}
The other term contributing in \eqref{eq:tildepz_bracket} can be written as
\begin{equation}\label{general_C12A}
\begin{split}
\tilde{\mathbf{p}}_z\otimes \tilde{\mathbf{p}}_w[C_{\mathbf{\underline{12}}}, \mathsf{A}_{\sigma\mathbf{\underline{1}}}(\sigma) ]
& = \frac{k}{(1-z^2)(1-w^2)} \Big(\frac{(1+3\mathsf{a}^2)a_1 + (1-\mathsf{a}^2)a_2}{2}\Big)^2
\\&\qquad\qquad \times
\Bigl(
\bigl(a_2-3a_1+\mathsf{a}^{-2}zw(a_2+a_1)\bigl)
[C^{\mathfrak{g}}_{\mathbf{\underline{12}}} ,\ell _{\tau \mathbf{\underline{1}}} - \may_{\tau \mathbf{\underline{1}}} ]
\\& \qquad \qquad\qquad\qquad\qquad
-\mathsf{a}^{-1}(w+z)(a_1+a_2)[C^{\mathfrak{g}}_{\mathbf{\underline{12}}} , \ell_{\sigma\mathbf{\underline{1}}}+\may_{\sigma\mathbf{\underline{1}}}]\Bigl) ~,
\end{split}
\end{equation}
where $\ell_\pm = \ell_\tau\pm\ell_\sigma$ and $\may_\pm = \may_\tau \pm \may_\sigma$, and we note that $\ell_\tau-\may_\tau$ and $\ell_\sigma +\may_\sigma$ are proportional to the temporal and spatial components of the currents $\mathcal J$ and $J$ respectively, which are defined as in eq.~\eqref{J and curly J}.

Substituting the specific values of $a_1$ and $a_2$ for the three different Drinfel'd doubles into \eqref{general_C12} and \eqref{general_C12A} and using the identity $[C^{\mathfrak{g}}_{\mathbf{\underline{12}}} , X_{\mathbf{\underline{1}}} + X_{\mathbf{\underline{2}}}] = 0$ for $X\in \mathfrak{g}$, we find that they reproduce, respectively, the terms proportional to $\delta^\prime(\sigma-\sigma^\prime)$ and $\delta(\sigma-\sigma^\prime)$ in the Maillet bracket~\eqref{Poisson_g} with the twist function given by \begin{equation}\label{general_twist} \varphi(z)= \frac{\mathsf{a}(1-z^2)} {(1+\varsigma \mathsf{a}^2\eta^2)(z^2+\varsigma \mathsf{a}^2\eta^2)} ~.
\end{equation}

For $\mathsf{a}=1$ the canonical structure is preserved as expected and the twist function coincides with that of~\cite{Delduc:2013fga}, see also~\cite{Vicedo:2015pna}.
Moreover, setting $\varsigma=0$ reproduces the rescaling of the twist function observed in~\cite{Baglioni:2025tsc} for the auxiliary field PCM. In general \eqref{general_twist} suggests that allowing $\mathsf{a}\neq1$ corresponds to a rescaling of the parameter $\eta\to \mathsf{a}\eta$ as well as an overall rescaling of the twist function.

\section{The complex and real doubles}\label{examples}

In this section we present the examples of the auxiliary field $\eta$- and $\lambda$-deformations.
By $\eta$-deformation we refer to the inhomogeneous Yang-Baxter deformation of~\cite{Klimcik:2002zj,Klimcik:2008eq}, i.e. where the defining operator $\mathcal{R}$ satisfies the non-split modified classical Yang-Baxter equation.
The $\lambda$-deformation~\cite{Sfetsos:2013wia} is shorthand for the homogeneous current-current deformation of the WZW model.
These two examples are based on the Drinfel'd doubles $\mathfrak{d}=\mathfrak{g}^{\mathbb{C}}$ and $\mathfrak{d}=\mathfrak{g}\oplus\mathfrak{g}$ respectively~\cite{Vicedo:2015pna,Klimcik:2015gba}, and
the $\lambda$-deformation can be interpreted as the Poisson-Lie T-dual of the $\eta$-deformation up to analytic continuation~\cite{Vicedo:2015pna,Hoare:2015gda,Klimcik:2015gba}.

The auxiliary field sigma models for the $\eta$- and $\lambda$-deformations have been constructed in~\cite{Bielli:2024fnp} and~\cite{Ferko:2026eci}.
Our goal is to show that the general construction outlined in sections \ref{sec:genafemodel} and \ref{sec:AFlax} works as expected.
In this section, we take the function $E(V)$ to be a function of $\nu=\langle V,\mathcal E_+V\rangle\langle V,\mathcal E_- V \rangle$ only.
As explained in section~\ref{sec:intchoice}, this implies that the Lax connection $\mathcal{L} = \mathbf{p}_z(\mathsf{A})$ where $\mathbf{p}_z$ is the map from the standard $\mathcal{E}$-model as constructed in~\cite{Severa:2017kcs,Lacroix:2020flf}.

\subsection{\texorpdfstring{$\eta$}{η}-deformation}

We first consider the Drinfel'd double $\mathfrak{d}=\mathfrak{g}^{\mathbb{C}}$ with bilinear form~\eqref{eq:bilinear2}
\begin{equation}
\big\langle x_1+iy_1,x_2+iy_2 \big\rangle=\eta^{-1}\operatorname{tr}(x_1 y_2+ x_2 y_1) ~, \qquad x_{1,2},y_{1,2}\in \mathfrak{g} ~,
\end{equation}
and linear map~\eqref{eq:eando}
\begin{equation}
\mathcal{E}(x+iy) = -\eta^{-1}y- i\,\eta x ~, \qquad x,y \in \mathfrak{g} ~.
\end{equation}
To recover the $\eta$-deformation we take the Lagrangian subalgebra to be $\mathfrak{b} = \operatorname{im}(\mathcal{R} + i )$ where $\mathcal{R}$ is an antisymmetric linear operator on $\mathfrak{g}$ satisfying the modified classical Yang-Baxter equation~\cite{Klimcik:2002zj,Klimcik:2008eq}.
After gauge-fixing $\hat{l} = {g} \in G$, the projection operators $\mathcal{E}\mathcal{P}\mathcal{E}_\pm$ are given by~\cite{Klimcik:2015gba}
\begin{equation}\label{EPYB}
\begin{aligned}
&\mathcal{E}\mathcal{P}\mathcal{E}_\pm(x + i y)
= (i + \mathcal{R}_g)\,\frac{1}{1 \mp \eta \mathcal{R}_g}\,(y \mp \eta x) ~, \qquad
{
\mathcal{R}_g = \operatorname{Ad}_{g} \mathcal{R} \operatorname{Ad}_g^{-1} ~.}
\end{aligned}
\end{equation}
Substituting this into the second-order $\mathcal{E}$-model action \eqref{EP-action}, we obtain the action of the $\eta$-deformation~\cite{Klimcik:2002zj}
\begin{equation}\label{YB-action}
S_{\eta}=
-\frac{{h}}{2}
\int d^{2}\sigma \,
\mathrm{tr}
\Big(
{j}_+ \,
\frac{1}{1-\eta \mathcal{R}_g}\,
{j}_-
\Big) ~,
\end{equation}
where we have included an additonal normalisation of $N=h$.

To obtain the auxiliary field $\eta$-deformation, we substitute the operators $\mathcal{E}$ and $\mathcal{P}$ \eqref{EPYB} in the second-order auxiliary field $\mathcal{E}$-model action \eqref{AF-EactionwithP}, along with the $\mathfrak{d}$-valued auxiliary field $V=v_\sigma-i\eta v_\tau$~\eqref{eq:exprforv}.
For this choice of $V$, we have $\nu=\big\langle V,\mathcal{E}_+V\big\rangle\big\langle V,\mathcal{E}_-V\big\rangle = \operatorname{tr}(v_+v_+)\operatorname{tr}(v_-v_-)$.
As in the derivation of the $\eta$-deformation~\eqref{YB-action} from the second-order $\mathcal{E}$-model action~\eqref{EP-action}, the 3d WZ term vanishes due to the choice of gauge $\hat{l} = {g}$ and we find the action for the auxiliary field $\eta$-deformation
\begin{equation}\label{AF-YBaction}
\begin{aligned}
S_{\mathrm{AF-}\eta}=h\int d^2\sigma\operatorname{tr}\Big(\frac{1}{2}({j}_--2v_-)\frac{1}{1-\eta\mathcal{R}_g}({j}_+-2v_+) - v_+v_-\Big) + h\int d^2\sigma E(\nu) ~,
\end{aligned}
\end{equation}
in agreement with the deformed action obtained recently in~\cite{Bielli:2024fnp}.
\unskip\footnote{{Recall that here $j_\pm = \partial_\pm g g^{-1}$, hence to compare with the results of~\cite{Bielli:2024fnp} we redefine $g \to g^{-1}$.\vspace{3pt}}}
Taking $E(\nu) = 0$ and the auxiliary fields on-shell, we recover the action of the $\eta$-deformation~\eqref{YB-action}.

We now compute the Lax connection for the deformed action~\eqref{AF-YBaction} generalising the construction of~\cite{Severa:2017kcs}
as described in the previous section.
Using the decomposition of the algebra $\mathfrak{d} = \mathfrak{g}^{\mathbb{C}} = \mathfrak{g} \otimes \mathbb{C}$, we write the current as $\mathsf{A}=\ell_{\mathrm{re}}+i\ell_{\mathrm{im}}$.
Recalling the basis $e_\pm = \frac{1\mp i \eta}{\sqrt{1+\eta^2}}$ of~\cite{Severa:2017kcs}
\unskip\footnote{In~\cite{Severa:2017kcs} the basis of $\mathcal{V}^0_\pm$ is written as $e_\pm=e^{\pm i\phi}$ for $\phi\in(0,\pi/2)$, which can be expressed in terms of $\eta$ as $\cos{\phi}=\frac{1}{\sqrt{1+\eta^2}}$ and $\sin{\phi}=\frac{-\eta}{\sqrt{1+\eta^2}}$.\vspace{3pt}}
from eq.~\eqref{eq:epm}, we have $e_+ e_- = 1$, hence
\begin{equation}
\mathbf{q}_z (e_\pm) = \frac{\sqrt{1+\eta^2}}{1\pm z} ~.
\end{equation}
Acting with $\mathbf{p}_z = 1_{\mathfrak{g}}\otimes \mathbf{q}_z$ on $\mathsf{A}$, we find that the Lax connection takes the form
\begin{equation}\label{eq:Laxeta} \begin{aligned} \mathcal{L}(z)=\frac{1+\eta^2}{\eta(1-z^2)}( \eta \ell_{\mathrm{re}}+z{\ell_{\mathrm{im}}}) \end{aligned}~. \end{equation}
Following the procedure described in section \ref{sec:AFlax} and using eq.~\eqref{eq:auxlax}, we obtain
\unskip\footnote{When integrating out $b$ using \eqref{eomforB}, we simplify the operator $(1-\mathcal{P})$ by rewriting it as $2(1-\mathcal{P})=
\mathcal{E} \mathcal{P} (\mathcal{E}+1)+\mathcal{E} \mathcal{P} (\mathcal{E}-1)$, which follows from the property $\mathcal{E} \mathcal{P} \mathcal{E}=(1-\mathcal{P})$.\vspace{3pt}}
\begin{equation}
\begin{aligned}
{\ell_{\mathrm{im}\pm}}&=\mp\frac{\eta}{1\mp\eta \mathcal{R}_g}({j}_\pm-2v_\pm)~,\qquad
\ell_{\mathrm{re}\pm}=\frac{1}{1\mp\eta \mathcal{R}_g}(\pm 2 \eta \mathcal{R}_g v_\pm -j_\pm) ~.
\end{aligned}
\end{equation}
Substituting these expressions into~\eqref{eq:Laxeta}, we obtain the Lax connection for the auxiliary field $\eta$-deformation
\begin{equation}\label{LaxYB-AF}
\begin{aligned}
\mathcal{L}_\pm(z)& =\frac{J_\pm\pm z \mathcal{J}_\pm}{1-z^2} ~, \qquad
& \mathcal{J}_\pm & = \pm \frac{1+\eta^2}{\eta}{\ell_{\mathrm{im}}} = -\frac{1+\eta^2}{1\mp\eta \mathcal{R}_g}({j}_\pm-2v_\pm) ~,
\\ && J_\pm & = (1+\eta^2)\ell_{\mathrm{re}} = \mathcal{J}_\pm - 2(1+\eta^2)v_\pm ~,
\end{aligned}
\end{equation}
in agreement with the results of~\cite{Bielli:2024fnp}.
\unskip\footnote{{To compare with~\cite{Bielli:2024fnp} recall that we redefine $g \to g^{-1}$.} After this redefinition and sending $z\to-z$, we have that $J_\pm$ and $\mathcal{J}_\pm$ here are identified with $\hat{J}_\pm$ and $-\hat{\mathfrak{J}}_\pm$ there.\vspace{3pt}}

As expected, taking $\eta \to 0$ in the action~\eqref{AF-YBaction} recovers the auxiliary field PCM action~\eqref{PCM-AFaction}.
Correspondingly, the Lax connection \eqref{LaxYB-AF} reduces to that of the auxiliary field PCM first derived in~\cite{Ferko:2024ali}.
In the $\mathcal{E}$-model this limit must be taken with some care.
Considering the definitions of the operators and bilinear form in \eqref{EPYB}, it is necessary to appropriately rescale the generators of $\mathfrak{g}^{\mathbb{C}}$ before taking $\eta \to 0$. After performing this rescaling, we obtain
\begin{equation}\label{LaxAFSM}
\mathcal{L}_\pm(z)=\frac{-{j}_\pm \mp z ({j}_\pm-2v_\pm)}{1-z^2} ~,
\end{equation}
reproducing the Lax connection obtained in~\cite{Ferko:2024ali} up to conventions.

In the auxiliary field $\eta$-deformation, it is interesting to observe that the $\mathcal{E}$-model construction naturally leads to the identification of the flat and conserved currents used to build the Lax connection.
We see from~\eqref{LaxYB-AF} that the flat current $J_\pm$ is identified with the real part of $\mathsf{A}$, while the conserved current $\mathcal{J}_\pm$ is identified with the imaginary part.
This also holds in the PCM limit with the real and imaginary parts replaced by the components in $\mathfrak{g}$ and $\mathfrak{g}^{\mathrm{ab}}$, respectively.
The importance of identifying flat and conserved currents when building a Lax connection for the auxiliary field sigma models is discussed in~\cite{Bielli:2024fnp} and it would be interesting to see if the $\mathcal{E}$-model formalism provides a systematic way of identifying these starting from the Drinfel'd double.

\subsection{\texorpdfstring{$\lambda$}{λ}-deformation}
We now consider another choice for the Drinfel'd double $\mathfrak{d} = \mathfrak{g} \oplus \mathfrak{g}$, where for $ x,y \in \mathfrak{g}$, the element of the real double is written $(x,y)\in\mathfrak{d}$.
We introduce the parameter $\lambda$, defined in terms of $\eta$ as
\begin{equation}\label{lameta}
\lambda=\frac{1-\eta}{1+\eta} ~.
\end{equation}
In terms of $\lambda$, the invariant bilinear form~\eqref{eq:bilinear2} is
\begin{equation}\label{lambdato eta}
\big\langle (x_1,y_1),(x_2,y_2)\big\rangle
=
\frac{(1+\lambda)}{2(1-\lambda)} \operatorname{tr}(x_1 x_2-y_1y_2)~, \qquad x_{1,2},y_{1,2}\in \mathfrak{g} ~,
\end{equation}
and the linear map $\mathcal{E}$~\eqref{eq:eando} is
\begin{equation}
\begin{aligned}
\mathcal{E}(x,y)
&=
\bigg(
\frac{2y-(\lambda^{-1}+\lambda)x}{\lambda^{-1}-\lambda},
\,
\frac{(\lambda^{-1}+\lambda)y - 2x}{\lambda^{-1}-\lambda}
\bigg) ~, \qquad x,y\in \mathfrak{g} ~.
\end{aligned}
\end{equation}
To recover the current-current deformation of the WZW model known as the $\lambda$-deformation~\cite{Sfetsos:2013wia} we take the Lagrangian subalgebra to be {$\mathfrak{b} = \mathfrak{g}_{\mathrm{diag}}$}~\cite{Klimcik:2015gba}.
We gauge fix $\hat{l}=(g,1)$ such that the projection operators can be written as~\cite{Klimcik:2015gba}
\begin{equation}\label{lambdaEP}
\begin{aligned}
\mathcal{E}\mathcal{P}\mathcal{E}_\pm
(x,y)
&=
\bigg(
{\operatorname{Ad}_{g}}\,
\frac{1}{1-\lambda^{\pm 1}{\operatorname{Ad}_{g}}}
\bigl(y-\lambda^{\pm 1}x\bigr),
\,
\frac{1}{1-\lambda^{\pm 1}{\operatorname{Ad}_{g}}}
\bigl(y-\lambda^{\pm 1}x\bigr)
\bigg)~.
\end{aligned}
\end{equation}
Substituting into \eqref{EP-action} with the overall normalisation $N=4k\frac{1-\lambda}{1+\lambda}$, we obtain the action of the $\lambda$-deformation~\cite{Sfetsos:2013wia} with $k$ the level of the WZ term
\begin{equation}\label{lambdamodel}
\begin{aligned}
S_{\lambda}&=-\frac{k}{2}\int d^2\sigma\operatorname{tr}\bigg({j}_-\frac{1+\lambda{\operatorname{Ad}_g^{-1}}}{1-\lambda^{}{\operatorname{Ad}_{g}^{-1}}}
{j}_+\bigg)-\frac{k}{6}\int_{} d^{3}\sigma\,
\epsilon^{ijk}\,
\operatorname{tr}
\Bigl(
{j}_i\,
\bigl[{j}_j,\,
{j}_k
\bigr]
\Bigr) ~.
\end{aligned}
\end{equation}
The limit $\lambda\rightarrow0$, which corresponds to $\eta \to 1$~\eqref{lameta}, leads to the WZW action~\cite{Witten:1983ar,Novikov:1982ei}.

To construct the auxiliary field $\lambda$-deformation, we substitute the operators \eqref{lambdaEP} in the second-order auxiliary field $\mathcal{E}$-model action~\eqref{AF-EactionwithP}, with the $\mathfrak{d}$-valued auxiliary field given by
\begin{equation}\label{lambdaV}
\begin{aligned}
V=\frac{1}{(1+
\lambda)}(\lambda v_+-v_-,v_+-\lambda v_-) ~,
\end{aligned}
\end{equation}
which is equivalent to the expression in~\eqref{eq:exprforv} written in terms of $\lambda$~\eqref{lameta}.
This choice of $V$ can also be found by analytically continuing the $\mathfrak{g}^\mathbb{C}$-valued $V=v_\sigma-i\eta v_\tau$ used to construct the auxiliary field $\eta$-deformation above.
Accordingly, it retains the property that $\nu=\big\langle V,\mathcal E_+V\big\rangle\big\langle V,\mathcal{E}_-V\big\rangle = \operatorname{tr}(v_+v_+)\operatorname{tr}(v_-v_-)$.
The action for the auxiliary field $\lambda$-deformation is
\unskip\footnote{The function $E(\nu)$ can be redefined to absorb the prefactor $4\frac{1-\lambda}{1+\lambda}$ coming from the normalisation $N$.\vspace{3pt}}${}^{,}$
\unskip\footnote{To recover the Lax connection of the non-abelian T-dual of the auxiliary field PCM~\cite{Bielli:2024khq} we can use the limiting procedure of~\cite{Sfetsos:2013wia} where the $\lambda$-deformation is shown to yield the non-abelian T-dual of the PCM taking $\lambda\to1$ and $k\to \infty$.
In particular, we parametrise $g = \exp\left(-\frac{h}{2k}\phi\right)$ and $
\lambda = \exp\left(-\frac{h}{2k}\right)$ where $
\phi \in \mathfrak{g}$. \vspace{3pt}}
\begin{equation}\label{AF-lambda}
\begin{aligned}
S_{\mathrm{AF}-\lambda}&=k\int d^2\sigma
\operatorname{tr} \bigg(\frac{1}{2}\Big({j}_--4{v}_-\frac{(1-\lambda)}{1+\lambda \operatorname{Ad}_g}\Big)\frac{1+\lambda\operatorname{Ad}_g}{1-\lambda^{}\operatorname{Ad}_{g}}
\Big({j}_++\frac{(1-\lambda)\operatorname{Ad}_g}{1+\lambda\operatorname{Ad}_g}4{v}_+\Big)\\
&\hspace{215pt}+2{v}_-\frac{
(1-\lambda)}{(1+\lambda)}\frac{(\lambda+\operatorname{Ad}_g)}{(1+\lambda\operatorname{Ad}_g)}2{v}_+\bigg)
\\ &\qquad +4k\frac{1-\lambda}{1+\lambda} \int d^2\sigma E(\nu) {- \frac{k}{6}}\int_{} d^{3}\sigma\,
\epsilon^{ijk}\,
\operatorname{tr}
\big(
{j}_i\,
[
{j}_j,\,
{j}_k
]
\bigr) ~.
\end{aligned}
\end{equation}
Up to conventions, this reproduces the results recently derived in~\cite{Ferko:2026eci}.
Varying the auxiliary field, we find the equations of motion for $v_\pm$
\begin{equation}\label{eomforVlambda}
\begin{aligned}
&
(1+\lambda){j}_+-{2
(\lambda-\operatorname{Ad}_g)}{v}_+
-{4(1-\lambda\operatorname{Ad}_g)}v_-\operatorname{tr}(v_+v_+) E_\nu =0 ~,\\
&(1+\lambda){j}_--{2
(1-\lambda\operatorname{Ad}_g^{})}{v}_-
-{4(\lambda-\operatorname{Ad}_g)}v_+\operatorname{tr}(v_-v_-) E_\nu=0 ~.
\end{aligned}
\end{equation}
Taking the auxiliary fields on-shell using these equations, while setting $E(\nu)=0$, we recover the action of the $\lambda$-deformation \eqref{lambdamodel} as expected.

We now turn to the integrability of the auxiliary field $\lambda$-deformation~\eqref{AF-lambda} again following the discussion in the previous section generalising the construction of~\cite{Severa:2017kcs}.
We write the current $\mathsf{A}=(\ell_1,\ell_2) \in \mathfrak{g}\oplus \mathfrak{g}$ and take the basis of~\cite{Severa:2017kcs} $e_+=(1,\lambda)$ and $e_-=(\lambda,1)$, which is equivalent to eq.~\eqref{eq:epm} written in terms of $\lambda$~\eqref{lameta}.
{
Therefore, $e_+e_- = (\lambda,\lambda) $, hence
\begin{equation}
\mathbf{q}_z(e_\pm) = \frac{2\lambda}{(1+\lambda)(1\pm z)} ~.
\end{equation}}
Acting with $\mathbf{p}_z = 1_{\mathfrak{g}} \otimes \mathbf{q}_z$ on $\mathsf{A}$, we find the Lax connection takes the form
\begin{equation}\label{eq:Laxlambda}
\begin{aligned}
\mathcal{L}( z)
= \frac{2}{(1+\lambda)(\lambda^{-1}-\lambda)} \Big(
\frac{1}{1+z}\bigl(\ell_1 - \lambda \ell_2\bigr)+ \frac{1}{1-z}\bigl(\ell_2- \lambda \ell_1\bigr)
\Big) ~.
\end{aligned}
\end{equation}
Again following the procedure described in section~\ref{sec:AFlax} and using eq.~\eqref{eq:auxlax}, we obtain
\begin{equation}
\begin{aligned}
{\ell_1}_\pm&=-\frac1{1-\lambda^{\pm 1}\operatorname{Ad}_g}\big( {{j}}_\pm+2(1-\lambda^{\pm 1})\operatorname{Ad}_g^{}{v}_\pm\big) ~, \\
{\ell_2}_\pm& = \frac1{\operatorname{Ad}_g-\lambda^{\mp 1}} \big({{j}}_\pm-2(1-\lambda^{\mp 1}){v}_\pm\big) ~.
\end{aligned}
\end{equation}
Substituting into~\eqref{eq:Laxlambda} results in the following Lax connection
\begin{equation}\label{laxlambda-AF}
\begin{aligned}
\mathcal{L}_\pm(z)= \frac{J_\pm
\pm z\mathcal{J}_\pm}{1 - z^2} ~,
\end{aligned}
\end{equation}
where
\begin{equation}
\begin{aligned}
J_\pm= \frac{2\lambda}{(1+\lambda)(1-\lambda^2)}\Big(
(1-\lambda)(\ell_{1\pm} + \ell_{2\pm})
\Big) ~,\qquad
\mathcal{J}_\pm= \frac{\pm2\lambda}{(1+\lambda)(1-\lambda^2)}\Big(
(1+\lambda)(\ell_{2\pm} - \ell_{1\pm})
\Big) ~,
\end{aligned}
\end{equation}
matching the Lax connection obtained in~\cite{Ferko:2026eci} up to conventions.

The currents $J$ and $\mathcal{J}$ satisfy the commutation relations~\eqref{eq:commutators} when the auxiliary fields are on-shell, and while fully on-shell they are flat and conserved respectively.
This implies that the Lax connection \eqref{laxlambda-AF} is flat on-shell, consistent with the integrability of the auxiliary field $\lambda$-deformation.
Furthermore, the $\mathcal{E}$-model construction again naturally leads to the identification of the flat and conserved currents, with the flat current $J$ identified with the diagonal part of $\mathsf{A}$ and the conserved current $\mathcal{J}$ with the antidiagonal part.

\section{Conclusion}\label{sec:conclusion}

In this work, we have developed a first-order $\mathcal{E}$-model
formulation of auxiliary field sigma models and investigated the
conditions under which classical integrability is preserved.
Our construction introduces an auxiliary
field $V$ valued in the Drinfel'd double $\mathfrak{d}$,
together with a function $E(V)$.
Importantly, the auxiliary field couples to the $\mathcal{E}$-model in a universal way for any choice of the Drinfel'd double $\mathfrak{d}$ and operator $\mathcal{E}$.
This provides a unified formulation of the different integrable auxiliary field sigma models that have recently been
constructed in the literature
\cite{Ferko:2024ali,Bielli:2024khq,Bielli:2024ach,Bielli:2024fnp,Bielli:2025uiv,Bielli:2026ggs,Ferko:2026eci}.

Starting from the auxiliary field $\mathcal{E}$-model for a general
Drinfel'd double~\eqref{eq:actemodelgen} and integrating out the degrees of freedom associated with a Lagrangian subalgebra, we derived the
corresponding second-order action~\eqref{AF-EactionwithP}. Different choices of the Drinfel'd double $\mathfrak{d}$, operator
$\mathcal{E}$ and Lagrangian subalgebra then allow us to
recover known auxiliary field integrable sigma models.
In particular, we demonstrated this for the PCM and its non-abelian T-dual in section~\ref{sec:auxEmodel} and the $\eta$- and $\lambda$-deformations in section~\ref{examples}.

\medskip

One of our main goals was to identify conditions that would ensure the classical integrability of the auxiliary field $\mathcal{E}$-model \eqref{eq:actemodelgen}.
This question was addressed in~\cite{Severa:2017kcs} for the standard $\mathcal{E}$-model. The approach presented in~\cite{Severa:2017kcs} is to construct a constant linear one-parameter map $\mathbf{p}_z$ satisfying
\begin{equation}
[\mathbf{p}_z(\mathcal{E}_+ U),\mathbf{p}_z(\mathcal{E}_- U)]
=\mathbf{p}_z[\mathcal{E}_+ U,\mathcal{E}_- U] ~, \qquad U \in \mathfrak{d} ~,
\end{equation}
for a given Drinfel'd double $\mathfrak{d}$ and operator $\mathcal{E}$.
If such a map can be constructed, then the theory is classically integrable and the Lax connection is given by $\mathbf{p}_z(\mathsf{A})$ where $\mathsf{A}$ is a Drinfel'd double valued 1-form specified in terms of the fields that is flat on-shell.
We generalised this construction to the auxiliary
field $\mathcal{E}$-model by considering an analogous map
$\tilde{\mathbf{p}}_z$ for which
$\tilde{\mathbf{p}}_z(\mathsf{A})$ defines a flat Lax
connection. The integrability condition becomes
\begin{equation}
\begin{aligned}\label{eq:integrabilitycondition2}
&[\tilde{\mathbf{p}}_z(\mathcal{E}_+ V
+\tfrac12\mathcal{E}_-E_V),
\tilde{\mathbf{p}}_z(\mathcal{E}_- V
-\tfrac12\mathcal{E}_+E_V)]
=
\tilde{\mathbf{p}}_z
[\mathcal{E}_+V+\tfrac12\mathcal{E}_-E_V,
\mathcal{E}_-V-\tfrac12\mathcal{E}_+E_V]~, \qquad V \in \mathfrak{d} ~.
\end{aligned}
\end{equation}
If such a map exists for a given function
$E(V)$, then the auxiliary field $\mathcal{E}$-model is classically integrable.

The map $\mathbf{p}_z$ is known for a large class of integrable sigma models that can be found from the 4d Chern-Simons formalism~\cite{Lacroix:2020flf}.
Given a standard $\mathcal{E}$-model that is classically integrable, in section~\ref{sec:intchoice} we asked for which functions $E(V)$ we can find a map $\tilde{\mathbf{p}}_z$ such that the auxiliary field $\mathcal{E}$-model remains integrable.
For the class of functions with the property
\begin{equation}
\mathcal{E}_\pm E_V \propto \mathcal{E}_\pm V ~,
\end{equation}
the same map $\mathbf{p}_z$ can also be used to construct the Lax connection
of the auxiliary field $\mathcal{E}$-model. This includes
arbitrary functions of the invariant $\nu$ introduced
in \eqref{nudefndouble}, encompassing T\textoverline{T}-like
deformations, and higher-spin
generalisations~\cite{Bielli:2024ach,Bielli:2025uiv}.
This demonstrates that a large class of auxiliary field
deformations preserve the classical integrability
of the corresponding standard $\mathcal{E}$-model by construction.

We also constructed more general solutions to the
integrability condition \eqref{eq:integrabilitycondition2} for specific Drinfel'd doubles that take the form $\mathfrak{g}\otimes W$, which have the property $\tilde{\mathbf{p}}_z \neq \mathbf{p}_z$.
In particular, this includes functions $E(V)$ that depend on both $\nu$ and $p=\langle V,\mathcal{O}\mathcal{E}V\rangle = \operatorname{tr}(v_+v_-)$, generalising the results of~\cite{Baglioni:2025tsc}.
It would be interesting to examine whether the construction of $\tilde{\mathbf{p}}_z$ can be extended to more general classes of Drinfel'd doubles, such as those considered in~\cite{Lacroix:2020flf}, to obtain integrable auxiliary field sigma models.

\medskip

There are several directions for further investigation.
One natural extension is to consider degenerate
$\mathcal{E}$-models~\cite{Klimcik:1996np,Klimcik:2019kkf,Klimcik:2021bqm,Liniado:2023uoo}, which would incorporate a wider class of integrable auxiliary field
sigma models, including the bi-Yang-Baxter model, the symmetric space sigma model, as well as more general $\mathbb{Z}_N$ coset models~\cite{Bielli:2024fnp, Bielli:2024oif, Cesaro:2024ipq}.
It would also be interesting to understand how the
$\mathcal{E}$-model formulation connects with other approaches
to auxiliary field deformations. In~\cite{Baglioni:2025tsc}
the Courant-Hilbert approach to integrable deformations
was related to auxiliary field sigma models through the
introduction of an auxiliary scalar field $\mu$, providing an alternative
description.
More recently, in~\cite{Baglioni:2026mii} (see also~\cite{Fukushima:2026znr}), an auxiliary metric
interpretation was developed, where auxiliary scalar
fields were understood as Beltrami differentials
parametrising the worldsheet metric.
This extends the results of~\cite{Sakamoto:2025hwi} where these ideas were understood from 4d Chern-Simons.
More generally, given the close connection between $\mathcal{E}$-models, in particular in their second-order form, and 4d Chern-Simons~\cite{Lacroix:2020flf}, it would be important to
understand the relation between the auxiliary field $\mathcal{E}$-model constructed here, the 4d Chern-Simons approach of~\cite{Sakamoto:2025hwi}, 4d Chern-Simons with auxiliary fields~\cite{Fukushima:2024nxm} and the Courant-Hilbert construction of~\cite{Fukushima:2025tlj,Fukushima:2026gan}.

\section*{Acknowledgements}

We are grateful to Daniele Bielli, Christian Ferko, Sergey Frolov, Sylvain Lacroix, Liam Smith, Gabriele Tartaglino-Mazzucchelli and Benoît Vicedo for useful discussions related to this project, and Sylvain Lacroix, and Gabriele Tartaglino-Mazzucchelli for comments on the draft. N.\,B. is supported by a postgraduate scholarship at the University of Queensland. B.\,H. and P.\,S. are supported by a UKRI Future Leaders Fellowship Renewal (grant number UKRI2067). B.\,H. also acknowledges the STFC Consolidated Grants ST/X000591/1 and UKRI4226.

\section*{Declaration of AI use}

Generative AI was used through Search AI and AI Overviews powered by Google Gemini, including to assist with verifying details of the $\mathcal{E}$-model algebraic setup that appears in published work cited above, and to identify references to the literature. The authors take full responsiblity for the content of this paper.

\bibliographystyle{nb}
\bibliography{refs}

\end{document}